\documentclass[reprint, aps,prl,notitlepage, nofootinbib,longbibliography,floatfix]{revtex4-2}

\usepackage[utf8]{inputenc}
\usepackage{graphicx}  
\usepackage{physics}
\usepackage{esint}
\usepackage{amssymb}  
\usepackage{mathtools}
\usepackage{amsmath}
\usepackage{amsthm}
\usepackage{mathrsfs}
\usepackage[colorlinks=true,linkcolor=blue,citecolor=magenta,urlcolor=magenta,plainpages=false,pdfpagelabels]{hyperref}
\usepackage{color,xcolor,colortbl}
\usepackage{bm}
\usepackage[most]{tcolorbox}
\usepackage[normalem]{ulem}
\usepackage{cleveref}
\crefname{equation}{Eq.}{Eqs.}
\Crefname{equation}{Equation}{Equations}
\crefname{figure}{Fig.}{Figs.}
\Crefname{figure}{Figure}{Figures}
\usepackage[normalem]{ulem}

\newcommand{\bea}{\begin{eqnarray}}
\newcommand{\eea}{\end{eqnarray}}
\newcommand{\tH}{\text{H}}
\newcommand{\tE}{\text{E}}

\newcommand{\tp}{\text{p}}
\newcommand{\td}{\text{d}}
\newcommand{\tin}{\text{in}}
\newcommand{\tdn}{\text{dn}}
\newcommand{\tup}{\text{up}}
\newcommand{\tdown}{\text{down}}
\newcommand{\tB}{\text{B}}
\newcommand{\tout}{\text{out}}
\newcommand{\om}{\omega}
\newcommand{\kB}{k_{\text{B}}}
\newcommand{\tS}{{\text{S}}}
\newcommand{\tacc}{{\text{acc}}}
\newcommand{\tmax}{{\text{max}}}
\newcommand{\tPage}{{\text{vac}}}

\newcommand{\tBH}{{\text{BH}}}

\newcommand{\tph}{{\text{ph}}}
\newcommand{\tgr}{{\text{gr}}}
\newcommand{\tnu}{{\nu}}

\newcommand{\sectitle}[1]{\textit{#1}.--}

\begin{document}

\title{Black Holes in Thermal Environments: From Primordial to Supermassive}
\author{Dimitrios Kranas}
\email{dimitrioskranas@gmail.com}
\affiliation{Instituto de Física Corpuscular (IFIC), CSIC‐Universitat de València, Spain}
\affiliation{Laboratoire de Physique de l’Ecole Normale Sup\'erieure, ENS, CNRS, Universit\'e PSL, Sorbonne Universit\'e, Universit\'e Paris Cit\'e, 75005 Paris, France}
\affiliation{Universidad Carlos III de Madrid, Departamento de Matem\'{a}ticas.
Avenida de la Universidad 30 (edificio Sabatini), 28911 Legan\'{e}s (Madrid), Spain}
\author{Emmanouil Bougioukoglou}
\email{s6emboug@uni-bonn.de}
\affiliation{Argelander-Institute for Astronomy, University of Bonn, Auf dem Hügel 71, 53121 Bonn,
Germany}
\author{Vincent Vennin}
\email{vincent.vennin@gmail.com}
\affiliation{Laboratoire de Physique de l’Ecole Normale Sup\'erieure, ENS, CNRS, Universit\'e PSL, Sorbonne Universit\'e, Universit\'e Paris Cit\'e, 75005 Paris, France}

\begin{abstract}
We study Hawking evaporation of black holes immersed in a thermal bath rather than in the quantum vacuum. We identify a critical mass above which black holes grow without bound, and below which they eventually evaporate. Primordial black holes formed during the radiation era are born much colder than the bath, but strikingly close to this threshold, by an amount set by the collapse efficiency. Thus, they initially grow, reach a maximum mass, and evaporate only much later. This substantially extends their lifetime and may provide seeds for supermassive black holes.
\end{abstract}

\maketitle

\sectitle{Introduction}
Quantum-field effects in the curved spacetime of a black hole (BH) cause it to radiate thermally at the Hawking temperature, and thus to lose mass~\cite{Hawking_1974,Hawking_1975}. The emitted spectrum is that of a blackbody, whose temperature $T_\tH$ depends on the mass, angular momentum and charge of the BH, modulated by greybody factors induced by the surrounding gravitational potential~\cite{Page_evaporation_I,Page_evaporation_II,Page_evaporation_III}. For a non-rotating, uncharged BH of mass $M$, $T_\tH=\hbar c^3/(8\pi G k_{\mathrm{B}}M)$, and the BH evaporates after a time
\begin{equation}
\label{eq:tPage}
   t_{\tPage} = \frac{2\pi}{3\alpha}\frac{G^2}{\hbar c^4}M^3 \sim 10^{67}\,\mathrm{years} \times\left(\frac{M}{M_\odot}\right)^3\, ,
\end{equation}
where the coefficient $\alpha$ depends on the detailed properties of the particles being radiated \cite{Page_evaporation_I}.

The evaporation time far exceeds the age of the universe for astrophysical BHs, but not necessarily for primordial black holes (PBHs), which form from the direct gravitational collapse of large density fluctuations in the early universe~\cite{Zeldovich:1967lct, Hawking:1971ei, Carr:1974nx}. According to \cref{eq:tPage}, PBHs with initial masses below $10^{11}\,\mathrm{kg}$ have all evaporated by now, and PBHs lighter than $10^6\, \mathrm{kg}$ evaporate before big-bang nucleosynthesis (BBN)~\cite{Carr:2009jm,Carr:2020gox}. These values are pivotal in cosmology. First, only PBHs that have not yet evaporated can be the dark matter~\cite{Chapline:1975ojl}; the best candidates lie in the so-called asteroid-mass range ($10^{14}$--$10^{20}\, \mathrm{kg}$), while lighter PBHs are constrained by the astrophysical and cosmological effects of their Hawking emission and cannot constitute all of dark matter~\cite{Carr:2016drx,Carr:2020gox}. Second, below $10^{6}\, \mathrm{kg}$, these constraints no longer apply and PBHs may form in large abundance. Ultra-light PBHs may even dominate the universe for a transient period and reheat it when they evaporate~\cite{Anantua:2008am, Zagorac:2019ekv, Inomata:2020lmk, Hooper:2019gtx, Papanikolaou:2020qtd}, leaving only a stochastic gravitational-wave background behind~\cite{Papanikolaou:2020qtd, Domenech:2020ssp}. Heavier PBHs may also serve as seeds for early structure formation~\cite{Meszaros:1975ef, Afshordi:2003zb} and for the supermassive BHs in galactic nuclei~\cite{10.1093/mnras/206.2.315, Bean:2002kx}, which are otherwise difficult to explain through standard accretion onto astrophysical BHs. They may also provide low-spin progenitors~\cite{DeLuca:2019buf} for some of the BH mergers detected by gravitational-wave experiments~\cite{Escriva:2022duf, Carr:2023tpt, LISACosmologyWorkingGroup:2023njw}. Finally, the large density perturbations from which PBHs form induce gravitational waves through non-linear effects~\cite{Ananda:2006af, Baumann:2007zm}, which could explain the recent pulsar-timing array detections~\cite{EPTA:2023xxk, NANOGrav:2023hvm}.

These values assume that BHs evaporate in vacuum. However, PBHs form in the radiation era, when the universe is filled with a thermal bath of photons known as the cosmic microwave background (CMB). In this work, we therefore revisit BH evaporation in a photon bath, extending the analysis of \cite{essay, Nayak_2011, Rice:2017avg, Masina_2020, Das:2025vts, Gonin:2026pqv, Kallifatides:2026sik,Haque:2026,DeLuca:2023bellomo}. Denoting by $T_{\mathrm{E}}$ the temperature of the bath, we find that BHs evaporate only when $T_{\mathrm{H}}>T_{\mathrm{E}}$, and gain mass when $T_{\mathrm{H}}<T_{\mathrm{E}}$. We identify a critical mass above which BHs grow without bound, even though $T_{\mathrm{E}}$ decreases as the universe expands (since $T_{\mathrm{H}}\propto M^{-1}$ then decreases faster). PBHs turn out to be born close to this critical mass: they first grow, up to a maximum mass set by the efficiency of the gravitational collapse they originate from, until the bath has cooled down enough for evaporation to start. Their lifetime then differs significantly from the above estimates, and we discuss several cosmological consequences. \\

\sectitle{Black holes in a thermal bath}
The Hawking effect combines two processes: 1) two-mode squeezing near the horizon, producing an outgoing flux of positive-energy particles---\textit{Hawking radiation}---entangled with an infalling flux, followed by 2) classical wave scattering between the outgoing Hawking flux and an infalling mode.
The first process produces a blackbody spectrum at temperature $T_\tH$, which the second modulates by the greybody factors, i.e., the fraction of the flux transmitted through the gravitational barrier to future null infinity. Quantum-field fluctuations around a BH can thus be described as a three-in to three-out scattering problem~\cite{Wald_1975,Frolov_Novikov}, a well-established description recently used to quantify the entanglement produced by rotating BHs in a thermal bath~\cite{Kerr_entanglement}. For completeness, we review this construction in the supplemental material.

The thermal bath transfers positive-energy particles to the BH through the late-time infalling mode that scatters with the outgoing Hawking flux. Its mean occupation number at frequency $\omega$ is given by the Bose--Einstein distribution $n_\tE(\omega)=[e^{\hbar\omega/(\kB T_\tE)}-1]^{-1}$, and, as for the outgoing flux, only a fraction given by the greybody factors passes through the gravitational barrier. In contrast, the Hawking progenitor modes are peaked at ultra-high frequencies at early times~\cite{Hawking_1975}, so their occupation number is negligible if $T_\tE$ is below the Planck temperature: they remain in their vacuum state. Since stimulated Hawking emission requires incoming quanta in these modes~\cite{Wald:1976ka,Bekenstein:1977mv}, it does not occur (contrary to what was recently claimed in~\cite{Kalita_2025}). Only the late-time mode, which does not take part in particle creation, transfers part of the thermal flux. 

Restricting first to photons, in both emission and absorption (other species are included in the cosmological application below), and generalizing~\cite{Page_evaporation_I}, we find that the BH mass evolves according to
\begin{equation}
\frac{\td M}{\td t}=\frac{\hbar c^4}{\pi G^2}\frac{ I_{\tph}\left[y(t)\right]-I_{\tph}(1)}{M^2}\, , \label{eq:mass_ODE}
\end{equation}
where
\begin{equation}
y=\frac{T_{\mathrm{E}}}{T_{\mathrm{H}}}
\end{equation}
is the temperature of the bath relative to that of the BH and
\begin{equation}
I_{\tph}(y)=\int_0^{+\infty}\td x \sum_{\ell=1}^{+\infty}(2\ell+1)\frac{x\Gamma^\tph_{x\ell}}{e^{8\pi x/y}-1} \label{eq:Iy}
\end{equation}
is the dimensionless emission rate, where $\ell$ is the multipole number of the bath's excitations (already summed over the azimuthal number $m$), $x= G \om M/c^3$ their rescaled frequency, and $\Gamma^\tph_{x\ell}$ the photon greybody factors. Note that $M$ enters \cref{eq:mass_ODE} both explicitly and through $T_\tH$ in $y$.

Since $I_{\tph}(y)$ increases with $y$, a BH hotter than the bath ($y<1$) emits more than it absorbs, so it loses mass, heats up, and evaporates ever faster, while a colder one ($y>1$) accretes, cools down, and Hawking emission becomes ever more subdominant. In a bath of constant temperature, the equilibrium $y=1$ is thus unstable~\cite{Hawking:1976de,Gibbons:1976pt}. In an expanding universe, where $T_{\mathrm{E}}$ decreases, evaporation proceeds even faster if $y<1$ and, as shown below, can eventually take over even if $y>1$ initially. Overall, the bath prolongs the lifetime of BHs, and our goal is to assess by how much. 

To evaluate the emission and accretion rates, one first needs to compute the greybody factors $\Gamma_{s\omega\ell}$. For massless bosonic fields of spin $s=0,\,1,\,2$ on Schwarzschild spacetime, the radiative degree of freedom 
of a mode with Killing frequency $\omega$ and angular momentum $\ell$ satisfies the radial equation~\cite{Price_1972_II,Bardeen_1973,Arbey_2021}

\begin{equation}
\frac{\td ^2 \psi_{s\omega\ell}}{\td r_*^{\,2}}+\frac{1}{c^2}\left[\omega^2-V_{s\ell}(r)\right]\psi_{s\omega\ell}=0\, ,
\label{eq:radial_mode_ODE}
\end{equation}
where $r_*=r+r_\tS\ln\left|\frac{r}{r_\tS}-1\right|$ is the tortoise coordinate, $r_\tS=2GM/c^2$ is the Schwarzschild radius and
\begin{equation}
V_{s\ell}(r):=c^2\left(1-\frac{r_\tS}{r}\right)\left[\frac{\ell(\ell+1)}{r^2}+(1-s^2)\frac{r_\tS}{r^3}\right]
\label{eq:KGpotential}
\end{equation}
is the effective potential. We impose purely ingoing modes near the horizon and propagate them far from the BH, where the ratio of the ingoing and outgoing amplitudes gives the greybody factors. The resulting $I_{\tph}(y)$ is computed numerically in the supplemental material; in particular, $I_{\tph}(1)\simeq 1.06\times 10^{-4}$ sets the Hawking emission rate in \cref{eq:mass_ODE}. We now solve \cref{eq:mass_ODE} in the two limits $y\gg 1$ and $y\ll 1$. \\

\sectitle{Accretion and emission}
When $y\gg 1$, i.e., $T_\tE\gg T_\tH$, accretion dominates and $I_{\tph}(y)$ can be estimated as follows. For $s=1$, the potential~\eqref{eq:KGpotential} peaks at $r=3r_\tS/2$, where $V_{\mathrm{max}}=c^6\ell(\ell+1)/(27 G^2M^2)$, so modes with $\omega\gg V^{1/2}_{\mathrm{max}}$ propagate freely while those with $\omega\ll V^{1/2}_{\mathrm{max}}$ are trapped behind the barrier. Approximating $\Gamma_{x\ell}^\tph\sim\Theta(\omega-V^{1/2}_{\mathrm{max}})=\Theta(x-\sqrt{\ell(\ell+1)/27})$, with $\Theta$ the Heaviside function, is only valid far from the transition, but for $y\gg 1$ the kernel in \cref{eq:Iy} varies slowly with $x$, so the details of the transition are mostly irrelevant. This leads to  
\begin{equation}
I_{\tph}(y)\simeq \frac{9}{20480} y^4  \label{eq:Iy_analytical}
\end{equation}
at large $y$, which provides an excellent fit to the full numerical result (see \cref{fig:Iy}).

When $y\gg 1$, $I_{\tph}(y)\gg I_{\tph}(1)$ and \cref{eq:mass_ODE} gives
\begin{equation}
\label{eq:M(t):acc}
M_{\tacc}(t) = \frac{M_0}{1-\frac{1}{t_\tacc} \int_{t_0}^t \frac{T_\tE^4(t')}{T_\tE^4(t_0)}\td t'}\, ,
\end{equation}
where ``acc'' refers to the accreting phase, and the accretion time scale is given by
\begin{equation}
\label{eq:tacc:def}
t_\tacc^{-1}=  \frac{9\pi^3}{5}\frac{G^2 \kB^4}{\hbar^3 c^8}M_0 T_\tE^4(t_0)  \, .
\end{equation}
In a bath of constant temperature, $M$ diverges after a time $t_\tacc$. Before this happens, the backreaction of the BH on its environment can no longer be neglected, and our calculation likely breaks down. It nonetheless shows that the BH mass grows significantly over the time scale $t_\tacc$. 

Note that \cref{eq:M(t):acc} has the same form as relativistic Bondi accretion onto a BH in a steady fluid~\cite{Bondi_1952, Michel_1972, Malec_1999, Babichev_2004}
\begin{equation}
\label{eq:relativistic:Bondi:accretion}
    \frac{\td M}{\td t}=4\pi\lambda \frac{G^2 M^2}{c^5}(\rho_\infty+P_\infty)\, ,
\end{equation}
where $\rho_\infty$ and $P_\infty$ are the fluid's energy density and pressure far from the BH, and $\lambda$ is a dimensionless coefficient that depends on the fluid's density profile and equation of state. For a photon bath, $P=\rho/3$ and $\rho=\pi^2\kB^4 T_\tE^4/(15\hbar^3 c^3)$, so \cref{eq:relativistic:Bondi:accretion} reproduces \cref{eq:M(t):acc} with $\lambda=(3/2)^4$,\footnote{In the hydrodynamic regime, Bondi accretion of a relativistic perfect fluid with $P=\rho/3$ gives $\lambda=6\sqrt{3}$~\cite{Babichev_2004}, about twice the value obtained in \cref{eq:mass_ODE} from
the absorption of freely propagating photons.\label{footnote:Bondi:lambda}} a remarkable agreement given that the two derivations rely on very different frameworks (quantum field theory in curved spacetime with a thermal bath versus classical accretion of a perfect relativistic fluid). 

In an expanding universe, $T_\tE$ decreases and \cref{eq:M(t):acc} need not diverge. More precisely, for a background with equation-of-state parameter $w=P/\rho$, $T_\tE\propto a^{-1}\propto t^{-n}$, where $a$ is the scale factor and $n=2/[3(1+w)]$, which leads to
\begin{equation}
\label{eq:Macc:cosmo}
M_{\tacc}(t) = \frac{M_0}{1+\frac{1}{4n-1}\frac{t_0}{ t_{\mathrm{acc}}}\left[\left(\frac{t_0}{t}\right)^{4n-1}-1\right]}\, .    
\end{equation}
For $-1<w<5/3$, $4n-1>0$ and $M$ grows with time. Defining
\begin{equation}
\xi\equiv \frac{1}{4n-1}\frac{t_0}{t_{\mathrm{acc}}}\, ,
\end{equation}
$M$ reaches the asymptotic value $M_\tmax=M_0/(1-\xi)$ if $\xi<1$, and diverges at $t=t_0(1-1/\xi)^{-1/(4n-1)}$ otherwise.
The fate of BHs in cosmology thus critically depends on how $\xi$ compares to one, which we further discuss below.

In the opposite regime, $y\ll 1$, the second term in \cref{eq:mass_ODE} dominates and one recovers Page's law
\begin{equation}
M_{\tPage}(t)=M_0\left(1-\frac{t-t_0}{t_{\tPage}}\right)^{1/3}\, , \label{eq:M_Page}
\end{equation}
with $t_\tPage$ given by \cref{eq:tPage} for $M=M_0$ and $\alpha=2 I_{\tph}(1)\simeq 2.11\times 10^{-4}$.

\begin{figure}[!t]
\centering
\includegraphics[width=\linewidth]{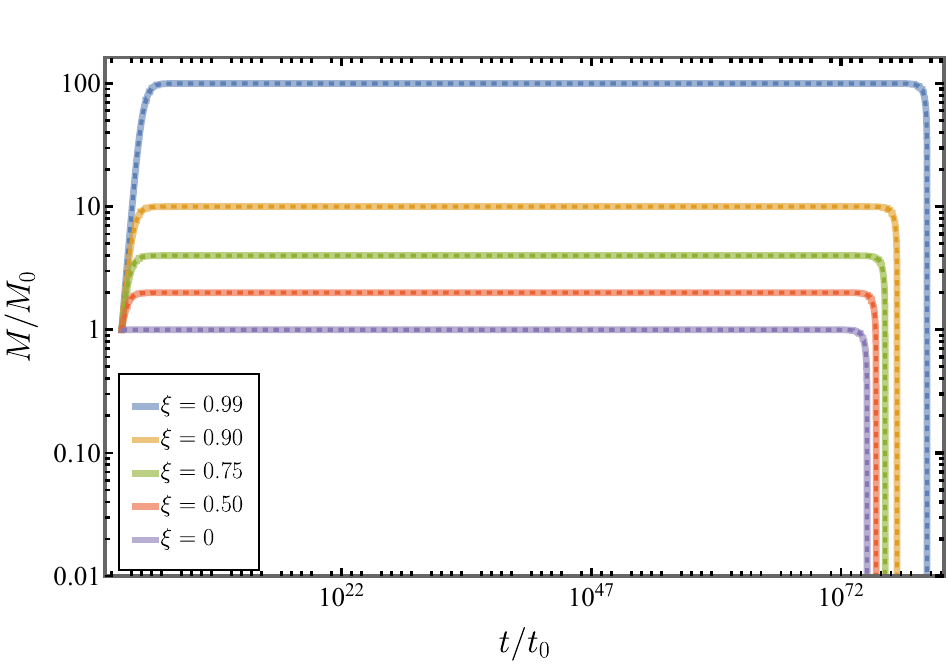}
\caption{BH mass evolution in the radiation era ($w=1/3$, $n=1/2$) for subcritical values $\xi<1$, with $t_0=1\,\mathrm{s}$ and $M_0=M_\odot$. Solid lines: numerical solution of \cref{eq:mass_ODE}; dashed lines: analytical approximation~\labelcref{eq:Macc:cosmo,eq:M_Page,eq:mass_proxy}. Unlike in Page's case ($\xi=0$), where the mass only decreases, accretion first makes the mass grow to a maximum before Hawking evaporation takes over, which extends the BH lifetime by an amount that critically depends on $\xi$. 
}  
\label{fig:M_vs_t_power_law}
\end{figure}

In what follows, we thus approximate
\begin{equation}
M(t)=
\begin{cases}
M_{\tacc}(t)\quad\text{if}\quad y(t)>1\\
M_{\tPage}(t)\quad\text{if}\quad y(t)\leq 1
\end{cases}, \label{eq:mass_proxy} 
\end{equation}
where, in $M_{\text{vac}}(t)$, $t_0$ and $M_0$ are replaced by $t_*$, the time at which $y=1$, and $M_{\text{acc}}(t_*)=M_{\text{max}}$. \Cref{fig:M_vs_t_power_law} shows excellent agreement with a full numerical integration of \cref{eq:mass_ODE}, for large $y_0$ and subcritical $\xi$, as relevant for PBHs (see below). Since $t_\tPage/t_\tacc=3 y_0^4/(10240\alpha)$, this regime corresponds to $t_\tPage\gg t_\tacc$. For $t_0<t<t_*$, where $t_*\simeq t_0[y_0/(1-\xi)]^{1/n}$ (assuming $y_0\gg 1$), the BH accretes and its mass approaches $M_\tmax$; for $t>t_*$, Hawking evaporation takes over. The total lifetime is thus the duration $t_*$ of the accreting phase plus that of the evaporation from $M_\tmax$:
\begin{equation}
\label{eq:tBH}
t_\tBH = t_0\left(\frac{y_0}{1-\xi}\right)^{1/n} +
\frac{t_\tPage}{(1-\xi)^3}\, ,
\end{equation}
where the second term dominates since the accreting phase is much shorter than the evaporating one for $y_0\gg 1$. \\

In a more realistic setup, BHs also emit other particles, mostly gravitons and neutrinos besides photons~\cite{Page_evaporation_I}. To account for these contributions in the emission channel, we replace $I_{\tph}(1)$ in \cref{eq:mass_ODE} with $I_{\tph}(1)+I_{\tgr}(1)+I_{\nu,1}(1)+I_{\nu,2}(1)+I_{\nu,3}(1)$. For gravitons, we use \cref{eq:Iy} with $y=1$, replacing the photon greybody factors with those of gravitons (computed as for photons, by solving \cref{eq:radial_mode_ODE} with $s=2$) and starting the summation from $\ell=2$. We find $I_{\tgr}(1)=1.20\times 10^{-5}$. For neutrinos, we compute the emission rate using \cref{eq:Iy} with $y=1$, replacing $-1$ with $+1$ in the denominator and taking the lower bound of the frequency integral as $x_{i,\text{min}}=\mu_i:=\frac{G}{\hbar c}m_iM$, where $m_i$ is the rest mass of the $i$-th neutrino eigenstate. The neutrino greybody factors $\Gamma^{\tnu}_{\mu_i x \ell}$ are evaluated by numerically solving the radial part of the Dirac equation, and the details will be presented in a separate work. For $\mu_i\ll 1$, i.e., $m_i\ll \frac{\hbar c}{GM}$, we find $I_{\tnu,i}[\mu_i(m_i,M)]\approx 2.57\times 10^{-4}$, and $I_{\tnu,i}[\mu_i(m_i,M)]$ decreases rapidly with $\mu_i$, so that neutrinos can be neglected in the emission when $\mu_i\gtrsim 1$. In our calculation, we set the lightest neutrino mass to $m_1=0.01\, \text{eV}/c^2$. Using $\Delta m_{21}^2=7.49\times 10^{-5}\, \text{eV}^2/c^4$ and $\Delta m_{31}^2=2.534\times 10^{-3}\, \text{eV}^2/c^4$ \cite{Esteban_2024}, the other two masses are $m_2=\sqrt{m_1^2+\Delta m_{21}^2}=0.0132\, \text{eV}/c^2$ and $m_3=\sqrt{m_1^2+\Delta m_{31}^2}=0.0513\, \text{eV}/c^2$, which satisfy the Planck 2018 upper bound $\sum_i m_i<0.12\, \text{eV}/c^2$ \cite{Planck_2018}.

\sectitle{Primordial black holes}
The above results are of particular relevance for PBHs.
Note that, as far as accretion is concerned, photons can be treated as free streaming if their mean free path is larger than the Schwarzschild radius. Accretion is most efficient shortly after PBH formation, when $r_\mathrm{S}$ is a sizeable fraction $\gamma$ of the Hubble radius. It remains so during the accreting phase of near-critical PBHs, whose mass grows roughly in proportion to $t$. Before photon decoupling, however, the Hubble radius is itself much larger than the photon mean free path. We therefore treat photons as free streaming only after they decouple from the primordial plasma at $t_{\mathrm{dec}}\simeq 1.17\times 10^{13}\,\mathrm{s}$, so \cref{eq:mass_ODE} applies only for $t>t_{\mathrm{dec}}$. For $t<t_{\mathrm{dec}}$, accretion is better described by fluid dynamics, i.e., by \cref{eq:relativistic:Bondi:accretion} with $\lambda=6\sqrt{3}$ instead of $\lambda=(3/2)^4$ (see footnote~\ref{footnote:Bondi:lambda}).

PBHs form when large density fluctuations re-enter the Hubble radius $c/H$. Their mass is a fraction $\gamma<1$ of the total mass contained in one Hubble volume. Using Friedmann's equation $H^2=8\pi G\rho/(3 c^2)$, one obtains
\begin{equation}
M_0=\gamma \frac{3(1+w)}{4}\frac{c^3}{G}t_0\, .\label{eq:M_0_PBH}
\end{equation}
For PBHs forming in the radiation era, $w=1/3$, and the energy density in Friedmann's equation is that of photons, $\rho=\pi^2\kB^4 T_\tE^4/(15\hbar^3 c^3)$. This leads to $y_0=(720)^{1/4}\sqrt{\gamma M_0/M_{\mathrm{Pl}}}$ 
where $M_{\mathrm{Pl}}$ is the reduced Planck mass, confirming that $y_0\gg 1$ for PBHs of cosmological interest ($M_0/M_{\mathrm{Pl}}>M_{\mathrm{Pl}}/H_{\mathrm{inf}}$ where $H_{\mathrm{inf}}$ is the Hubble parameter during inflation, which has to be sub-Planckian to account for the small amplitude of primordial fluctuations~\cite{Planck:2018jri}). Combining the above results, one also finds
\begin{equation}
\label{eq:xi:lambda:gamma}
\xi =\frac{1}{2}\lambda\gamma\, ,
\end{equation}
which is remarkably simple. 
Note that it does not rely on having
retained only photons in Friedmann's equation: when $y\gg 1$, the approximation leading to \cref{eq:Iy_analytical} does not depend on spin, i.e., every massless species is absorbed with the geometric-optics cross section $27\pi G^2M^2/c^4$, hence the accretion rate is proportional to the total energy density of the bath, $\rho=\frac{\pi^2}{30}g_*k_\mathrm{B}^4T_\mathrm{E}^4/(\hbar^3c^3)$, and $g_*$ cancels out in \cref{eq:xi:lambda:gamma}.\footnote{If different species are accreted with different coefficients $\lambda_i$, $\lambda$ in \cref{eq:xi:lambda:gamma} should be replaced by $\sum_i\lambda_i\rho_i/\rho$. This is the case between neutrino decoupling and photon decoupling, when photons are accreted as part of the plasma ($\lambda=6\sqrt{3}$) while neutrinos stream freely ($\lambda=(3/2)^4$).} If only photons were accreted, $\xi$ would instead be reduced by a factor $\rho_\gamma/\rho=2/g_*$, while $y_0$ would only change by a factor
$(2/g_*)^{1/4}$.

PBHs are thus subcritical provided gravitational collapse is not too efficient, i.e., $\gamma<0.2$ before decoupling and $\gamma<0.4$ after decoupling.\footnote{Even if a BH is born subcritical in the radiation era, one should check that it remains so in the matter era. The corresponding correction to the above criterion is suppressed by $t_0/t_{\mathrm{eq}}$ and therefore lies beyond the accuracy of the asymptotic-matching procedure.} The efficiency parameter $\gamma$ depends on the details of the density profile at the onset of gravitational collapse and, interestingly, Carr's first analytical estimate of $\gamma$, in 1975~\cite{Carr:1975qj}, gave $\gamma\simeq 0.2$. Numerical analyses~\cite{Musco:2004ak, Musco:2023dak} then confirmed that, unless PBHs form close to the threshold (in which case their mass is suppressed by critical scaling~\cite{Niemeyer:1997mt}), the efficiency parameter takes values $\gamma\sim 0.2$--$0.5$. 

Taken at face value, these results suggest that some PBHs may experience runaway growth in the supercritical regime, which
would amount to a cosmological catastrophe (see however~\cite{Harada:2004pf}). In this regime, our description also ceases to be valid: the BH mass becomes a sizeable fraction of the Hubble mass, so that its backreaction on the FLRW background can no longer be neglected, and accretion depletes the surrounding radiation faster than it is replenished, which slows down further growth. Let us however note that the above assumes that accretion starts at the moment of Hubble crossing. In practice, gravitational collapse may take a few tens of Hubble times to complete~\cite{Musco:2004ak, Musco:2023dak} and some additional time may be required for the local environment to reach thermal equilibrium again. Moreover, soon after Hubble crossing, the Schwarzschild radius is of the same order as the Hubble radius, which means that spacetime cannot be approximated as asymptotically flat. This may delay the onset of the accreting phase (at least as modeled above), thereby decreasing the effective value of $y_0$, and hence of $\xi$. Nonetheless, our analysis shows that PBHs are born close to criticality, $\xi\simeq 1$, which implies that their lifetime may be strongly increased---by a factor $(1-\xi)^{-3}$---compared to standard estimates. 

Another consequence of our results concerns BHs for which $t_*$ is smaller than the age of the universe, and whose mass is thus close to $M_\tmax=M_0/(1-\xi)$. Near-critical BHs can grow far beyond their initial mass, which could explain the existence of supermassive BHs in galactic nuclei. 

\begin{figure}[!t]
\centering
\includegraphics[width=\linewidth]{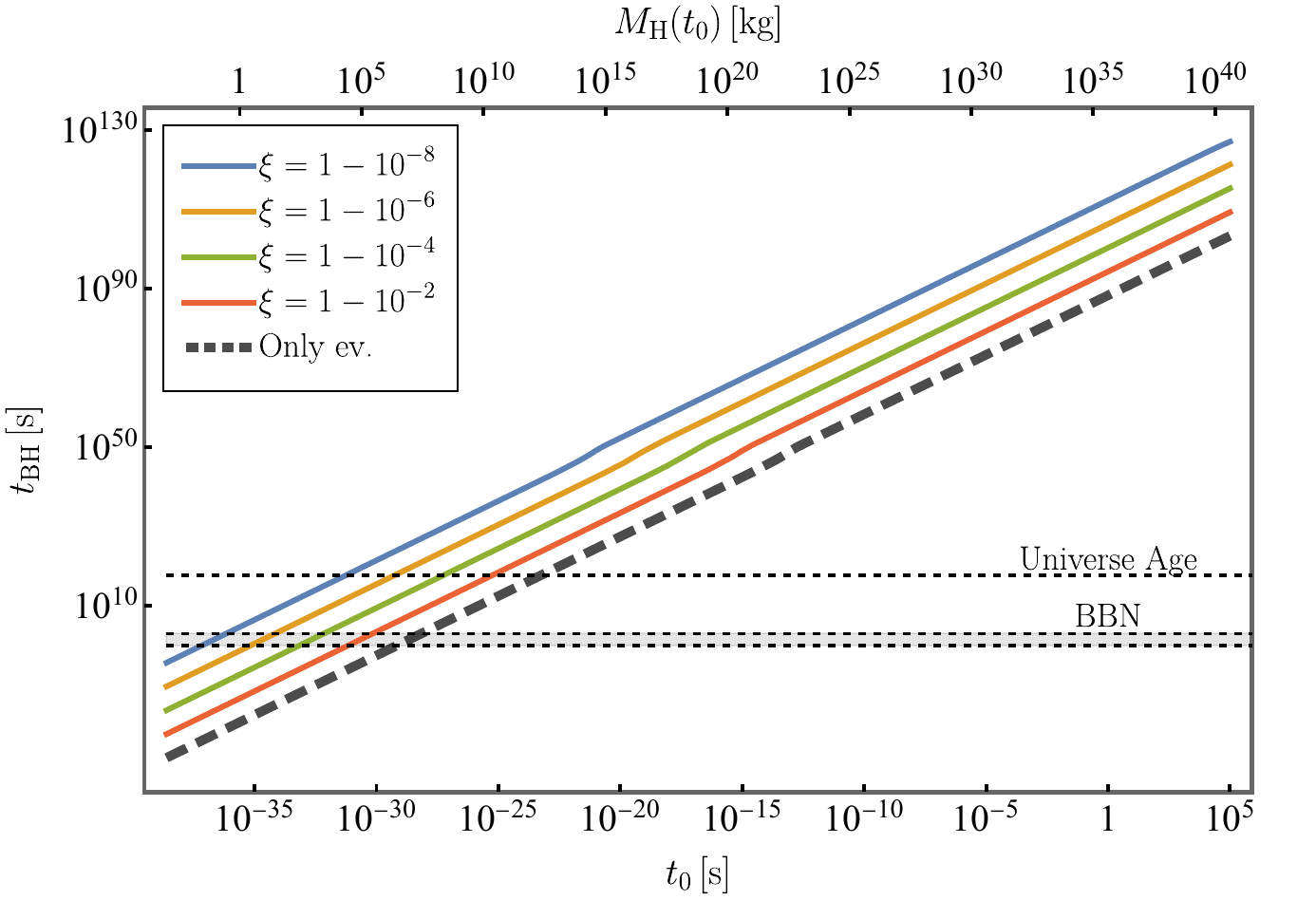}
\includegraphics[width=\linewidth]{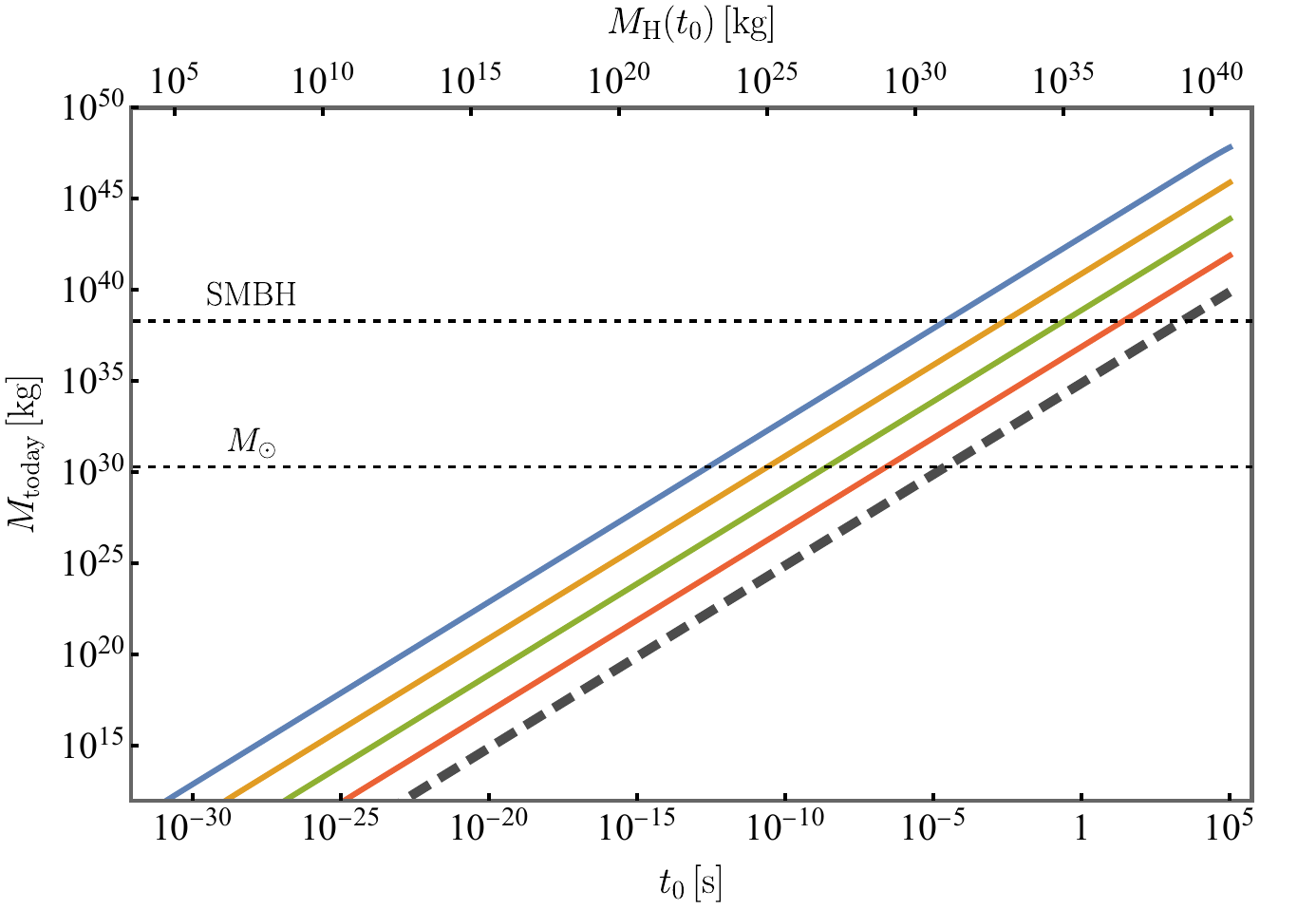}
\caption{Evaporation time (upper panel) and present-day mass (lower panel) of PBHs as a function of their formation time $t_0$. Each curve corresponds to a different value of $\xi$ near the critical value, and the black dashed lines to the case without accretion, i.e., with evaporation only (``Only ev.'').
} 
\label{fig:tev_vs_t0_PBH}
\end{figure}

To make these statements more quantitative, in \cref{fig:tev_vs_t0_PBH}, we display the lifetime and present-day mass of PBHs as a function of their formation time (hence of their initial mass). One can see that, depending on the collapse efficiency parameter $\gamma$, BHs may live much longer than vacuum Hawking evaporation would suggest. PBHs evaporating during BBN can have initial masses much smaller than the often-quoted value $10^6\,\mathrm{kg}$, and BHs evaporating today may start out with masses much smaller than $10^{11}\,\mathrm{kg}$. One can also check that supermassive BH seeds with masses $10^6$--$10^9\,M_\odot$ at the onset of the matter era may result from PBHs forming in the radiation era with masses $10^{-4}$--$10^{-1}\,M_\odot$ if they are near critical. Interestingly, these PBHs would form on scales $k\sim 10^7$--$10^8\,\mathrm{Mpc}^{-1}$, which are much smaller than those constrained by CMB spectral distortions, contrary to supermassive PBHs formed directly. The corresponding scalar-induced gravitational waves would lie in the frequency band probed by pulsar-timing arrays~\cite{Ananda:2006af, Baumann:2007zm, EPTA:2023xxk, NANOGrav:2023hvm}.\\

\sectitle{Conclusion}
When Hawking evaporation takes place in a radiation bath, BHs colder than the bath accrete while hotter ones evaporate. In an expanding universe, the long-term fate of a BH is set by the parameter $\xi=\lambda\gamma/2$ rather than by the comparison between $T_{\mathrm{H}}$ and $T_{\mathrm{E}}$ alone. PBHs form in a regime where $T_{\mathrm{E}} \gg T_{\mathrm{H}}$ but where $\xi$ is of order one, i.e., close to criticality:
starting from $M_0$, the mass first increases and reaches a maximum $M_{\mathrm{max}}=(1-\xi)^{-1} M_0$, before decaying after a time $t_{\tBH}\simeq (1-\xi)^{-3}t_\tPage$. 

We emphasize that our work differs from previous studies of radiation accretion by PBHs~\cite{Nayak_2011,Rice:2017avg,Jangra_2024,Masina_2020,Das:2025vts,Gonin:2026pqv,Kallifatides:2026sik,Haque:2026,DeLuca:2023bellomo} in its treatment of the absorption rate. In particular, we distinguish two physical regimes, depending on whether photons propagate freely or are tightly coupled to other particles in the plasma. In the former regime, we numerically compute the frequency-dependent greybody factors and the corresponding thermal absorption rate across the relevant temperature range, without restricting the calculation to low- or high-frequency approximations. In the plasma regime, relevant for PBH accretion during the radiation era, we instead employ the relativistic Michel--Babichev accretion law, whose coefficient is fixed by the radiation-fluid equation of state rather than chosen phenomenologically. This distinction is particularly important since the accretion coefficient directly controls the critical formation efficiency $\gamma_{\rm cr}=2/\lambda$. In particular, we obtain $\gamma_{\rm cr}=1/(3\sqrt{3})$ in the radiation-fluid regime, remarkably close to conventional estimates of the PBH formation efficiency, implying that near-critical accretion can substantially affect PBH mass evolution and evaporation lifetimes.

\textit{Note added.}---%
While this work was in progress, we shared some of our results with an author of \cite{Kallifatides:2026sik}, whose first version appeared subsequently and addresses a closely related question, without acknowledging this communication. On November 12, 2026, we also sent a draft of the present manuscript to the same author. The revised version of \cite{Kallifatides:2026sik}, posted on November 27, 2026, adopts the distinction between hydrodynamic and collisionless accretion, the terminology ``Michel--Babichev accretion'', and the resulting critical formation efficiency $\gamma_{\rm cr}=1/(3\sqrt{3})$ for an unperturbed radiation fluid. None of these elements appear in the first version of \cite{Kallifatides:2026sik}, whereas all were presented in the draft we shared. 

\section{Acknowledgments}  
We thank Ivan Agullo for insightful discussions. This work was supported by the Paris \^Ile-de-France Region. D.K. also acknowledges financial support through the Atracci\'{o}n de Talento C\'esar Nombela Grant No. 2023-T1/TEC-29023, funded by Comunidad de Madrid (Spain), as well as financial support via the Spanish Grant No. PID2023-149560NB-C21, funded by MCIU/AEI/\allowbreak 10.13039/\allowbreak 501100011033/\allowbreak FEDER, UE. D.K. also received support through Plan GenT2 (DEGENT) Grant No. CIDEXG/2026/54, funded
by Generalitat Valenciana (Spain), and the WOST (WithOut SpaceTime) project \cite{WOST}, led by the
Center for Spacetime and the Quantum (CSTQ), and supported by Grant ID 63683 from the John
Templeton Foundation (JTF). The opinions expressed in this publication are those of the authors
and do not necessarily reflect the views of the Center for Spacetime and the Quantum.

\bibliography{refs}

@article{Page_evaporation_I,
  title = {Particle emission rates from a black hole: Massless particles from an uncharged, nonrotating hole},
  author = {Page, Don N.},
  journal = {Phys. Rev. D},
  volume = {13},
  issue = {2},
  pages = {198--206},
  numpages = {0},
  year = {1976},
  month = {Jan},
  publisher = {American Physical Society},
  doi = {10.1103/PhysRevD.13.198},
  url = {https://link.aps.org/doi/10.1103/PhysRevD.13.198}
}

@article{Carr:1974nx,
    author = "Carr, Bernard J. and Hawking, S. W.",
    title = "{Black holes in the early Universe}",
    doi = "10.1093/mnras/168.2.399",
    journal = "Mon. Not. Roy. Astron. Soc.",
    volume = "168",
    pages = "399--415",
    year = "1974"
}

@article{Zeldovich:1967lct,
    author = "Zel'dovich, Ya. B. and Novikov, I. D.",
    title = "{The Hypothesis of Cores Retarded during Expansion and the Hot Cosmological Model}",
    journal = "Sov. Astron.",
    volume = "10",
    pages = "602",
    year = "1967"
}

@article{Hawking:1971ei,
    author = "Hawking, Stephen",
    title = "{Gravitationally collapsed objects of very low mass}",
    doi = "10.1093/mnras/152.1.75",
    journal = "Mon. Not. Roy. Astron. Soc.",
    volume = "152",
    pages = "75",
    year = "1971"
}

@article{Afshordi:2003zb,
    author = "Afshordi, N. and McDonald, P. and Spergel, D. N.",
    title = "{Primordial black holes as dark matter: The Power spectrum and evaporation of early structures}",
    eprint = "astro-ph/0302035",
    archivePrefix = "arXiv",
    doi = "10.1086/378763",
    journal = "Astrophys. J. Lett.",
    volume = "594",
    pages = "L71--L74",
    year = "2003"
}

@article{Meszaros:1975ef,
    author = "Meszaros, P.",
    title = "{Primeval black holes and galaxy formation}",
    journal = "Astron. Astrophys.",
    volume = "38",
    pages = "5--13",
    year = "1975"
}

@article{Chapline:1975ojl,
    author = "Chapline, George F.",
    title = "{Cosmological effects of primordial black holes}",
    doi = "10.1038/253251a0",
    journal = "Nature",
    volume = "253",
    number = "5489",
    pages = "251--252",
    year = "1975"
}

@article{Bean:2002kx,
    author = "Bean, Rachel and Magueijo, Joao",
    title = "{Could supermassive black holes be quintessential primordial black holes?}",
    eprint = "astro-ph/0204486",
    archivePrefix = "arXiv",
    doi = "10.1103/PhysRevD.66.063505",
    journal = "Phys. Rev. D",
    volume = "66",
    pages = "063505",
    year = "2002"
}

@article{10.1093/mnras/206.2.315,
    author = {Carr, B. J. and Rees, M. J.},
    title = {How large were the first pregalactic objects?},
    journal = {Monthly Notices of the Royal Astronomical Society},
    volume = {206},
    number = {2},
    pages = {315-325},
    year = {1984},
    month = {01},
    issn = {0035-8711},
    doi = {10.1093/mnras/206.2.315},
    url = {https://doi.org/10.1093/mnras/206.2.315},
}

@article{DeLuca:2019buf,
    author = "De Luca, V. and Desjacques, V. and Franciolini, G. and Malhotra, A. and Riotto, A.",
    title = "{The initial spin probability distribution of primordial black holes}",
    eprint = "1903.01179",
    archivePrefix = "arXiv",
    primaryClass = "astro-ph.CO",
    doi = "10.1088/1475-7516/2019/05/018",
    journal = "JCAP",
    volume = "05",
    pages = "018",
    year = "2019"
}

@incollection{Escriva:2022duf,
  author        = {Escriv{\`a}, Albert and K{\"u}hnel, Florian and Tada, Yuichiro},
  title         = {Primordial Black Holes},
  booktitle     = {Black Holes in the Era of Gravitational-Wave Astronomy},
  editor        = {Arca Sedda, Manuel and Bortolas, Elisa and Spera, Mario},
  publisher     = {Elsevier},
  pages         = {261--377},
  year          = {2024},
  doi           = {10.1016/B978-0-32-395636-9.00012-8},
  eprint        = {2211.05767},
  archivePrefix = {arXiv},
  primaryClass  = {astro-ph.CO}
}

@article{Kallifatides:2026sik,
    author = "Kallifatides, Dimitris S. and Papanikolaou, Theodoros and Saridakis, Emmanuel N.",
    title = "{Ultra-fast growth of primordial black holes through radiative absorption}",
    eprint = "2601.18708",
    archivePrefix = "arXiv",
    primaryClass = "astro-ph.CO",
    journal = " "
}

@article{Carr:2023tpt,
    author = "Carr, Bernard and Clesse, Sebastien and Garcia-Bellido, Juan and Hawkins, Michael and Kuhnel, Florian",
    title = "{Observational evidence for primordial black holes: A positivist perspective}",
    eprint = "2306.03903",
    archivePrefix = "arXiv",
    primaryClass = "astro-ph.CO",
    doi = "10.1016/j.physrep.2023.11.005",
    journal = "Phys. Rept.",
    volume = "1054",
    pages = "1--68",
    year = "2024"
}

@article{NANOGrav:2023hvm,
	author = "Afzal, Adeela and others",
	collaboration = "NANOGrav collaboration",
	title = "{The NANOGrav 15 yr Data Set: Search for Signals from New Physics}",
	journal = "The Astrophysical Journal Letters",
	volume = "951",
	number = "1",
	year = "2023",
	pages = "L11",
	eprint = "2306.16219",
	doi = "10.3847/2041-8213/acdc91"
}

@article{EPTA:2023xxk,
    author = "Antoniadis, J. and others",
    collaboration = "EPTA, InPTA",
    title = "{The second data release from the European Pulsar Timing Array - IV. Implications for massive black holes, dark matter, and the early Universe}",
    eprint = "2306.16227",
    archivePrefix = "arXiv",
    primaryClass = "astro-ph.CO",
    doi = "10.1051/0004-6361/202347433",
    journal = "Astron. Astrophys.",
    volume = "685",
    pages = "A94",
    year = "2024"
}

@article{Baumann:2007zm,
    author = "Baumann, Daniel and Steinhardt, Paul J. and Takahashi, Keitaro and Ichiki, Kiyotomo",
    title = "{Gravitational Wave Spectrum Induced by Primordial Scalar Perturbations}",
    eprint = "hep-th/0703290",
    archivePrefix = "arXiv",
    doi = "10.1103/PhysRevD.76.084019",
    journal = "Phys. Rev. D",
    volume = "76",
    pages = "084019",
    year = "2007"
}

@article{Ananda:2006af,
    author = "Ananda, Kishore N. and Clarkson, Chris and Wands, David",
    title = "{The Cosmological gravitational wave background from primordial density perturbations}",
    eprint = "gr-qc/0612013",
    archivePrefix = "arXiv",
    doi = "10.1103/PhysRevD.75.123518",
    journal = "Phys. Rev. D",
    volume = "75",
    pages = "123518",
    year = "2007"
}

@article{LISACosmologyWorkingGroup:2023njw,
  author        = {Bagui, Eleni and Clesse, S{\'e}bastien and De Luca, Valerio
                   and Ezquiaga, Jose Mar{\'i}a and Franciolini, Gabriele
                   and Garc{\'i}a-Bellido, Juan and Joana, Cristian
                   and Jain, Rajeev Kumar and Kuroyanagi, Sachiko
                   and Musco, Ilia and Papanikolaou, Theodoros
                   and Raccanelli, Alvise and Renaux-Petel, S{\'e}bastien
                   and Riotto, Antonio and Ruiz Morales, Ester
                   and Scalisi, Marco and Sergijenko, Olga and {\"U}nal, Caner
                   and Vennin, Vincent and Wands, David},
  title         = {Primordial black holes and their gravitational-wave signatures},
  journal       = {Living Reviews in Relativity},
  volume        = {28},
  pages         = {1},
  year          = {2025},
  doi           = {10.1007/s41114-024-00053-w},
  eprint        = {2310.19857},
  archivePrefix = {arXiv},
  primaryClass  = {astro-ph.CO}
}

@article{Anantua:2008am,
    author = "Anantua, Richard and Easther, Richard and Giblin, John T.",
    title = "{GUT-Scale Primordial Black Holes: Consequences and Constraints}",
    eprint = "0812.0825",
    archivePrefix = "arXiv",
    primaryClass = "astro-ph",
    doi = "10.1103/PhysRevLett.103.111303",
    journal = "Phys. Rev. Lett.",
    volume = "103",
    pages = "111303",
    year = "2009"
}

@article{Zagorac:2019ekv,
    author = "Zagorac, J. Luna and Easther, Richard and Padmanabhan, Nikhil",
    title = "{GUT-Scale Primordial Black Holes: Mergers and Gravitational Waves}",
    eprint = "1903.05053",
    archivePrefix = "arXiv",
    primaryClass = "astro-ph.CO",
    doi = "10.1088/1475-7516/2019/06/052",
    journal = "JCAP",
    volume = "06",
    pages = "052",
    year = "2019"
}

@article{Inomata:2020lmk,
    author = "Inomata, Keisuke and Kawasaki, Masahiro and Mukaida, Kyohei and Terada, Takahiro and Yanagida, Tsutomu T.",
    title = "{Gravitational Wave Production right after a Primordial Black Hole Evaporation}",
    eprint = "2003.10455",
    archivePrefix = "arXiv",
    primaryClass = "astro-ph.CO",
    reportNumber = "IPMU 20-0029, DESY 20-042, DESY-20-042, CTPU-PTC-20-05",
    doi = "10.1103/PhysRevD.101.123533",
    journal = "Phys. Rev. D",
    volume = "101",
    number = "12",
    pages = "123533",
    year = "2020"
}

@article{Carr:2016drx,
    author = "Carr, Bernard and Kuhnel, Florian and Sandstad, Marit",
    title = "{Primordial Black Holes as Dark Matter}",
    eprint = "1607.06077",
    archivePrefix = "arXiv",
    primaryClass = "astro-ph.CO",
    reportNumber = "NORDITA-2016-83",
    doi = "10.1103/PhysRevD.94.083504",
    journal = "Phys. Rev. D",
    volume = "94",
    number = "8",
    pages = "083504",
    year = "2016"
}

@article{Hooper:2019gtx,
    author = "Hooper, Dan and Krnjaic, Gordan and McDermott, Samuel D.",
    title = "{Dark Radiation and Superheavy Dark Matter from Black Hole Domination}",
    eprint = "1905.01301",
    archivePrefix = "arXiv",
    primaryClass = "hep-ph",
    reportNumber = "FERMILAB-PUB-19-186-A",
    doi = "10.1007/JHEP08(2019)001",
    journal = "JHEP",
    volume = "08",
    pages = "001",
    year = "2019"
}

@article{Domenech:2020ssp,
    author = "Dom{\`e}nech, Guillem and Lin, Chunshan and Sasaki, Misao",
    title = "{Gravitational wave constraints on the primordial black hole dominated early universe}",
    eprint = "2012.08151",
    archivePrefix = "arXiv",
    primaryClass = "gr-qc",
    reportNumber = "YITP-20-156",
    doi = "10.1088/1475-7516/2021/11/E01",
    journal = "JCAP",
    volume = "04",
    pages = "062",
    year = "2021",
    note = "[Erratum: JCAP 11, E01 (2021)]"
}

@article{Papanikolaou:2020qtd,
    author = "Papanikolaou, Theodoros and Vennin, Vincent and Langlois, David",
    title = "{Gravitational waves from a universe filled with primordial black holes}",
    eprint = "2010.11573",
    archivePrefix = "arXiv",
    primaryClass = "astro-ph.CO",
    doi = "10.1088/1475-7516/2021/03/053",
    journal = "JCAP",
    volume = "03",
    pages = "053",
    year = "2021"
}

@article{Hawking:1976de,
    author = "Hawking, S. W.",
    title = "{Black Holes and Thermodynamics}",
    doi = "10.1103/PhysRevD.13.191",
    journal = "Phys. Rev. D",
    volume = "13",
    pages = "191--197",
    year = "1976"
}

@article{Gibbons:1976pt,
    author = "Gibbons, G. W. and Perry, M. J.",
    title = "{Black Holes and Thermal Green's Functions}",
    doi = "10.1098/rspa.1978.0022",
    journal = "Proc. Roy. Soc. Lond. A",
    volume = "358",
    pages = "467--494",
    year = "1978"
}

@article{Page_evaporation_II,
  title = {Particle emission rates from a black hole. II. Massless particles from a rotating hole},
  author = {Page, Don N.},
  journal = {Phys. Rev. D},
  volume = {14},
  issue = {12},
  pages = {3260--3273},
  numpages = {0},
  year = {1976},
  month = {Dec},
  publisher = {American Physical Society},
  doi = {10.1103/PhysRevD.14.3260},
  url = {https://link.aps.org/doi/10.1103/PhysRevD.14.3260}
}

@article{Page_evaporation_III,
  title = {Particle emission rates from a black hole. III. Charged leptons from a nonrotating hole},
  author = {Page, Don N.},
  journal = {Phys. Rev. D},
  volume = {16},
  issue = {8},
  pages = {2402--2411},
  numpages = {0},
  year = {1977},
  month = {Oct},
  publisher = {American Physical Society},
  doi = {10.1103/PhysRevD.16.2402},
  url = {https://link.aps.org/doi/10.1103/PhysRevD.16.2402}
}

@article{Hawking_1974,
  title={Black hole explosions?},
  author={Hawking, Stephen W.},
  journal={Nature},
  volume={248},
  number={5443},
  pages={30--31},
  year={1974},
  publisher={Nature Publishing Group},
  doi={10.1038/248030a0}
}

@article{Hawking_1975,
    author = "Hawking, S. W.",
    editor = "Gibbons, G. W. and Hawking, S. W.",
    title = "{Particle Creation by Black Holes}",
    doi = "10.1007/BF02345020",
    journal = "Commun. Math. Phys.",
    volume = "43",
    pages = "199--220",
    year = "1975",
    note = "[Erratum: Commun.Math.Phys. 46, 206 (1976)]"
}

@article{Wald_1975,
    author = "Wald, Robert M.",
    title = "{On Particle Creation by Black Holes}",
    doi = "10.1007/BF01609863",
    journal = "Commun. Math. Phys.",
    volume = "45",
    pages = "9--34",
    year = "1975"
}

@book{Frolov_Novikov,
  title={Black hole physics: Basic concepts and new developments},
  author={Frolov, Valeri and Novikov, Igor},
  volume={96},
  year={2012},
  publisher={Springer Science \& Business Media}
}

@article{Kerr_entanglement,
  title = {Entanglement from rotating black holes in thermal baths},
  author = {Agullo, Ivan and Brady, Anthony J. and Delhom, Adri\`a and Kranas, Dimitrios},
  journal = {Phys. Rev. D},
  volume = {110},
  issue = {2},
  pages = {025021},
  numpages = {16},
  year = {2024},
  month = {Jul},
  publisher = {American Physical Society},
  doi = {10.1103/PhysRevD.110.025021},
  url = {https://link.aps.org/doi/10.1103/PhysRevD.110.025021}
}

@article{PRL,
  title = {Quantum Aspects of Stimulated Hawking Radiation in an Optical Analog White-Black Hole Pair},
  author = {Agullo, Ivan and Brady, Anthony J. and Kranas, Dimitrios},
  journal = {Phys. Rev. Lett.},
  volume = {128},
  issue = {9},
  pages = {091301},
  numpages = {7},
  year = {2022},
  month = {Feb},
  publisher = {American Physical Society},
  doi = {10.1103/PhysRevLett.128.091301},
  url = {https://link.aps.org/doi/10.1103/PhysRevLett.128.091301}
}

@misc{essay,
    author = "Agullo, Ivan and Brady, Anthony J. and Kranas, Dimitrios",
    title = "{Event horizons are tunable factories of quantum entanglement}",
    eprint = "2209.09980",
    archivePrefix = "arXiv",
    primaryClass = "gr-qc",
    month = "9",
    year = "2022"
}

@article{Bondi_1952,
  author  = {Bondi, H.},
  title   = {On Spherically Symmetrical Accretion},
  journal = {Monthly Notices of the Royal Astronomical Society},
  volume  = {112},
  number  = {2},
  pages   = {195--204},
  year    = {1952},
  doi     = {10.1093/mnras/112.2.195}
}

@article{Michel_1972,
  author  = {Michel, F. C.},
  title   = {Accretion of Matter by Condensed Objects},
  journal = {Astrophysics and Space Science},
  volume  = {15},
  number  = {1},
  pages   = {153--160},
  year    = {1972},
  doi     = {10.1007/BF00649949}
}

@article{Malec_1999,
  author       = {Malec, Edward},
  title        = {Fluid accretion onto a spherical black hole: relativistic description versus Bondi model},
  journal      = {Physical Review D},
  volume       = {60},
  pages        = {104043},
  year         = {1999},
  doi          = {10.1103/PhysRevD.60.104043},
  eprint       = {gr-qc/9907028},
  archivePrefix= {arXiv},
  primaryClass = {gr-qc}
}

@article{Babichev_2004,
  author  = {Babichev, E. and Dokuchaev, V. and Eroshenko, Yu.},
  title   = {Black Hole Mass Decreasing due to Phantom Energy Accretion},
  journal = {Physical Review Letters},
  volume  = {93},
  pages   = {021102},
  year    = {2004},
  doi     = {10.1103/PhysRevLett.93.021102},
  eprint  = {gr-qc/0402089},
  archivePrefix = {arXiv},
  primaryClass  = {gr-qc}
}

@article{Nayak_2011,
  author  = {Nayak, Bibekananda and Singh, Lambodar Prasad},
  title   = {Accretion, primordial black holes and standard cosmology},
  journal = {Pramana},
  volume  = {76},
  number  = {1},
  pages   = {173--181},
  year    = {2011},
  doi     = {10.1007/s12043-011-0002-x},
  eprint  = {0905.3243},
  archivePrefix = {arXiv},
  primaryClass  = {astro-ph.CO}
}

@article{Masina_2020,
  author  = {Masina, Isabella},
  title   = {Dark matter and dark radiation from evaporating primordial black holes},
  journal = {The European Physical Journal Plus},
  volume  = {135},
  pages   = {552},
  year    = {2020},
  doi     = {10.1140/epjp/s13360-020-00564-9},
  eprint  = {2004.04740},
  archivePrefix = {arXiv},
  primaryClass  = {hep-ph}
}

@article{Jangra_2024,
  author       = {Jangra, Pratibha and Gaggero, Daniele and Kavanagh, Bradley J. and Diego, J. M.},
  title        = {The cosmic history of Primordial Black Hole accretion and its uncertainties},
  year         = {2024},
  journal      = {arXiv preprint},
  eprint       = {2412.11921},
  archivePrefix= {arXiv},
  primaryClass = {astro-ph.CO}
}

@incollection{DeLuca:2023bellomo,
  author    = {De Luca, Valerio and Bellomo, Nicola},
  title     = {The Accretion, Emission, Mass and Spin Evolution of Primordial Black Holes},
  booktitle = {Primordial Black Holes},
  editor    = {Byrnes, Christian T. and Franciolini, Gabriele and Harada, Tomohiro and Pani, Paolo and Sasaki, Misao},
  pages     = {331--358},
  year      = {2025},
  publisher = {Springer},
  doi       = {10.1007/978-981-97-8887-3_13},
  eprint    = {2312.14097},
  archivePrefix = {arXiv},
  primaryClass  = {astro-ph.CO}
}

@article{Kalita_2025,
title = {Black holes in thermal bath live shorter: implications for primordial black holes},
journal = {Physics Letters B},
pages = {141062},
year = {2026},
issn = {0370-2693},
doi = {https://doi.org/10.1016/j.physletb.2026.141062},
url = {https://www.sciencedirect.com/science/article/pii/S0370269326009123},
author = {Jitumani Kalita and Debaprasad Maity and Ayan Chatterjee}
}

@article{Das:2025vts,
    author = "Das, Santabrata and Haque, Md Riajul and Kalita, Jitumani and Karmakar, Rajesh and Maity, Debaprasad",
    title = "{Impact of general relativistic accretion on primordial black holes}",
    eprint = "2505.15419",
    archivePrefix = "arXiv",
    primaryClass = "astro-ph.CO",
    doi = "10.1103/q4ss-c4mp",
    journal = "Phys. Rev. D",
    volume = "112",
    number = "12",
    pages = "123540",
    year = "2025"
}

@article{Rice:2017avg,
    author = "Rice, Jared R. and Zhang, Bing",
    title = "{Cosmological evolution of primordial black holes}",
    eprint = "1702.08069",
    archivePrefix = "arXiv",
    primaryClass = "astro-ph.HE",
    doi = "10.1016/j.jheap.2017.02.002",
    journal = "JHEAp",
    volume = "13-14",
    pages = "22--31",
    year = "2017"
}

@article{Niemeyer:1997mt,
    author = "Niemeyer, Jens C. and Jedamzik, K.",
    title = "{Near-critical gravitational collapse and the initial mass function of primordial black holes}",
    eprint = "astro-ph/9709072",
    archivePrefix = "arXiv",
    doi = "10.1103/PhysRevLett.80.5481",
    journal = "Phys. Rev. Lett.",
    volume = "80",
    pages = "5481--5484",
    year = "1998"
}

@article{Musco:2004ak,
    author = "Musco, Ilia and Miller, John C. and Rezzolla, Luciano",
    title = "{Computations of primordial black hole formation}",
    eprint = "gr-qc/0412063",
    archivePrefix = "arXiv",
    doi = "10.1088/0264-9381/22/7/013",
    journal = "Class. Quant. Grav.",
    volume = "22",
    pages = "1405--1424",
    year = "2005"
}

@misc{Gonin:2026pqv,
  author        = {Gonin, Ma{\"e}l},
  title         = {Primordial Black Hole mass growth from neutrinos during the radiation era},
  year          = {2026},
  eprint        = {2607.09285},
  archivePrefix = {arXiv},
  primaryClass  = {astro-ph.CO}
}

@article{Musco:2023dak,
    author = "Musco, Ilia and Jedamzik, Karsten and Young, Sam",
    title = "{Primordial black hole formation during the QCD phase transition: Threshold, mass distribution, and abundance}",
    eprint = "2303.07980",
    archivePrefix = "arXiv",
    primaryClass = "astro-ph.CO",
    doi = "10.1103/PhysRevD.109.083506",
    journal = "Phys. Rev. D",
    volume = "109",
    number = "8",
    pages = "083506",
    year = "2024"
}

@article{Carr:1975qj,
    author = "Carr, Bernard J.",
    title = "{The Primordial black hole mass spectrum}",
    doi = "10.1086/153853",
    journal = "Astrophys. J.",
    volume = "201",
    pages = "1--19",
    year = "1975"
}

@article{Esteban_2024,
  author        = {Esteban, Ivan and Gonzalez-Garcia, M. C. and Maltoni, Michele and Martinez-Soler, Ivan and Pinheiro, Jo{\~a}o Paulo and Schwetz, Thomas},
  title         = {{NuFit-6.0: Updated global analysis of three-flavor neutrino oscillations}},
  journal       = {JHEP},
  volume        = {12},
  pages         = {216},
  year          = {2024},
  doi           = {10.1007/JHEP12(2024)216},
  eprint        = {2410.05380},
  archivePrefix = {arXiv},
  primaryClass  = {hep-ph}
}

@article{Planck_2018,
  author        = {Aghanim, N. and others},
  collaboration = {Planck},
  title         = {{Planck 2018 results. VI. Cosmological parameters}},
  journal       = {Astron. Astrophys.},
  volume        = {641},
  pages         = {A6},
  year          = {2020},
  doi           = {10.1051/0004-6361/201833910},
  eprint        = {1807.06209},
  archivePrefix = {arXiv},
  primaryClass  = {astro-ph.CO}
}

@article{Price_1972_II,
  author  = {Price, Richard H.},
  title   = {Nonspherical Perturbations of Relativistic Gravitational Collapse. II. Integer-Spin, Zero-Rest-Mass Fields},
  journal = {Physical Review D},
  volume  = {5},
  pages   = {2439--2454},
  year    = {1972},
  doi     = {10.1103/PhysRevD.5.2439}
}

@article{Bardeen_1973,
  author  = {Bardeen, James M. and Press, William H.},
  title   = {Radiation Fields in the Schwarzschild Background},
  journal = {Journal of Mathematical Physics},
  volume  = {14},
  pages   = {7--19},
  year    = {1973},
  doi     = {10.1063/1.1666175}
}

@article{Arbey_2021,
  author        = {Arbey, Alexandre and Auffinger, J{\'e}r{\'e}my and Geiller, Marc and Livine, Etera R. and Sartini, Francesco},
  title         = {Hawking Radiation by Spherically-Symmetric Static Black Holes for All Spins: Teukolsky Equations and Potentials},
  journal       = {Physical Review D},
  volume        = {103},
  pages         = {104010},
  year          = {2021},
  doi           = {10.1103/PhysRevD.103.104010},
  eprint        = {2101.02951},
  archivePrefix = {arXiv},
  primaryClass  = {gr-qc}
}

@misc{WOST,
  title        = {{WOST (WithOut SpaceTime) project}},
  howpublished = {\url{https://withoutspacetime.org}}
}

@misc{Haque:2026,
      title={When Primordial Black Holes Absorb During the Early Universe}, 
      author={Md Riajul Haque and Rajesh Karmakar and Yann Mambrini},
      year={2026},
      eprint={2601.16717},
      archivePrefix={arXiv},
      primaryClass={astro-ph.CO},
      url={https://arxiv.org/abs/2601.16717}, 
}

@article{Planck:2018jri,
    author = "Akrami, Y. and others",
    collaboration = "Planck",
    title = "{Planck 2018 results. X. Constraints on inflation}",
    eprint = "1807.06211",
    archivePrefix = "arXiv",
    primaryClass = "astro-ph.CO",
    doi = "10.1051/0004-6361/201833887",
    journal = "Astron. Astrophys.",
    volume = "641",
    pages = "A10",
    year = "2020"
}

@article{Wald:1976ka,
    author = "Wald, Robert M.",
    title = "{Stimulated Emission Effects in Particle Creation Near Black Holes}",
    doi = "10.1103/PhysRevD.13.3176",
    journal = "Phys. Rev. D",
    volume = "13",
    pages = "3176--3182",
    year = "1976"
}

@article{Bekenstein:1977mv,
    author = "Bekenstein, Jacob D. and Meisels, Amnon",
    title = "{Einstein A and B coefficients for a black hole}",
    doi = "10.1103/PhysRevD.15.2775",
    journal = "Phys. Rev. D",
    volume = "15",
    pages = "2775",
    year = "1977"
}

@article{Carr:2009jm,
    author = "Carr, B. J. and Kohri, Kazunori and Sendouda, Yuuiti and Yokoyama, Jun'ichi",
    title = "{New cosmological constraints on primordial black holes}",
    eprint = "0912.5297",
    archivePrefix = "arXiv",
    primaryClass = "astro-ph.CO",
    doi = "10.1103/PhysRevD.81.104019",
    journal = "Phys. Rev. D",
    volume = "81",
    pages = "104019",
    year = "2010"
}

@article{Carr:2020gox,
    author = "Carr, Bernard and Kohri, Kazunori and Sendouda, Yuuiti and Yokoyama, Jun'ichi",
    title = "{Constraints on primordial black holes}",
    eprint = "2002.12778",
    archivePrefix = "arXiv",
    primaryClass = "astro-ph.CO",
    doi = "10.1088/1361-6633/ac1e31",
    journal = "Rept. Prog. Phys.",
    volume = "84",
    number = "11",
    pages = "116902",
    year = "2021"
}

@article{Harada:2004pf,
    author = "Harada, Tomohiro and Carr, B. J.",
    title = "{Growth of primordial black holes in a universe containing a massless scalar field}",
    eprint = "astro-ph/0412135",
    archivePrefix = "arXiv",
    doi = "10.1103/PhysRevD.71.104010",
    journal = "Phys. Rev. D",
    volume = "71",
    pages = "104010",
    year = "2005"
}

\clearpage
\onecolumngrid

\makeatletter
\let\set@footnotewidth\set@footnotewidth@one
\let\compose@footnotes\compose@footnotes@one
\onecolumn@grid@setup
\makeatother

\appendix

\section{Supplemental material}
\subsection{Mode propagation and the Hawking effect}\label{apdx:modes}
\subsubsection{The setup}
Following Hawking's original work \cite{Hawking_1974,Hawking_1975}, Wald constructed \cite{Wald_1975} a basis of modes at past null infinity suitable for describing the Hawking process, by identifying the progenitors of the Hawking radiation, i.e., the modes whose evolution through the collapsing spacetime gives rise to the outgoing Hawking mode and its corresponding partner mode, which falls inside the BH. Hence, using Wald's basis, and including also the backscattering of Hawking quanta due to the gravitational barrier, the mode evolution can be efficiently described as a three-in to three-out scattering process (see \cite{Frolov_Novikov} for a detailed description). In this section, we identify these modes and describe their evolution as a scattering process leading both to the Hawking effect and to the transfer of positive-energy thermal quanta into the BH, which is relevant for the study of accretion.

\begin{figure}[!hb]
{\centering     
\includegraphics[width = 0.40\textwidth]{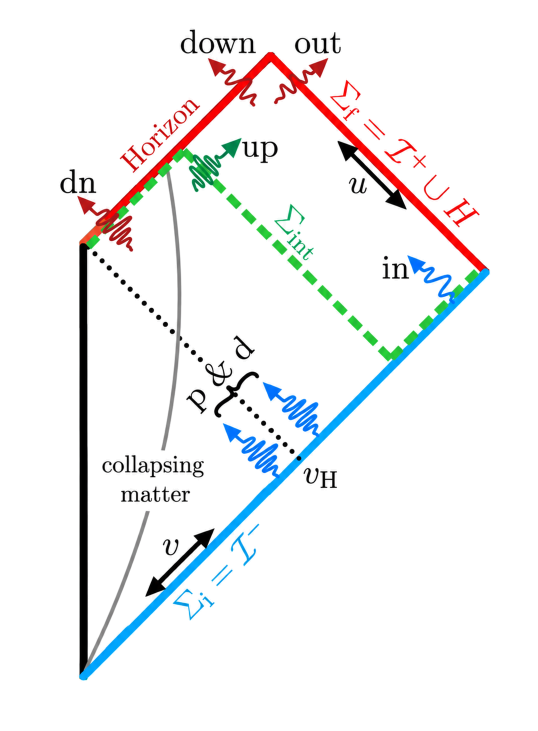}
}
\caption{Conformal diagram for the Hawking effect.} 
\label{fig:Penrose_diagram}
\end{figure}

In \cref{fig:Penrose_diagram}, we display the conformal, or Penrose, diagram depicting the modes participating in the Hawking process, and the relevant hypersurfaces. To keep track of light rays and define the null asymptotic past and future, we make use of the retarded $u:=t-r_*/c$ and advanced $v:=t+r_*/c$ null coordinates, where $r_*(r):=r+r_\tS\ln\left|\frac{r}{r_\tS}-1\right|$ is the tortoise coordinate and $r_\tS:=2GM/c^2$ is the Schwarzschild radius. The ingoing null rays relevant to the scattering originate at $\mathcal{I}^-$, which serves as the initial asymptotic hypersurface for the mode basis. This is the hypersurface where the ingoing modes are defined. By contrast, $\mathcal{I}^+$ is future null infinity, i.e., the asymptotic null hypersurface reached by outgoing radiation as $r\rightarrow +\infty$. Only light rays with $v<v_\tH$ reach $\mathcal{I}^+$ as $t\rightarrow+\infty$, while light rays with $v>v_\tH$ cross the horizon $H$ and fall inside the BH. Hence, a suitable Cauchy hypersurface for the final mode basis is the union $\mathcal{I}^+\cup H$. The relevant modes are defined below and their role in the Hawking effect and accretion is highlighted.

The modes participating in the Hawking effect have the same scattering structure for the different bosonic spins considered here. To avoid the additional gauge and polarization-tensor technicalities associated with higher-spin fields, we present the explicit construction of the mode basis for a massless scalar field. The interested reader is also referred to \cite{Frolov_Novikov} for additional details. 

Once the BH has formed, its exterior geometry is described by the Schwarzschild metric. A real, massless scalar field propagating on this background can be expanded in positive- and negative-frequency modes, the former of which have the form
\begin{equation}
f_{\omega \ell m}(t,r,\theta,\phi):=\frac{\psi_{\omega\ell}(r)}{r}\,e^{-i\omega t}\,Y_{\ell m}(\theta,\phi)\, , \label{eq:f_mode}
\end{equation}
where $Y_{\ell m}(\theta,\phi)$ are the spherical harmonics, $\psi_{\omega\ell}(r)$ is the radial part of the mode function, and $\omega$ is the Killing frequency associated with the Schwarzschild time $t$, which coincides asymptotically with the frequency at future null infinity $\mathcal{I}^+$.

The space of solutions of the full Klein--Gordon equation is endowed with the Klein--Gordon inner product
\begin{equation}
\langle f_{\omega\ell m},f_{\omega'\ell' m'} \rangle_{\text{KG}}:=i\int_{\Sigma} \dd \Sigma^\mu\left(f_{\omega\ell m}^*\partial_\mu f_{\omega'\ell' m'}-f_{\omega'\ell'm'}\partial_\mu f_{\omega\ell m}^*\right), \label{eq:KG_product}
\end{equation}
where $\dd \Sigma^\mu$ is the oriented surface element of the hypersurface $\Sigma$.

This product is used in the construction of orthonormal mode bases as we discuss below. 

\subsubsection{The ``up" (Hawking) mode and wavepacket construction}
Let us begin with the outgoing mode carrying the Hawking quanta created near the horizon $H$. Following the convention of \cite{Frolov_Novikov}, we denote this mode by the label ``up". Near the horizon, it takes the form
\begin{equation}
f^{\mathrm{up}}_{\omega \ell m}\big|_{\Sigma_{\text{int}}}
\approx\frac{1}{r\sqrt{4\pi\omega}}\,e^{-i\omega u}\,Y_{\ell m}(\theta,\phi). \label{eq:up_mode}
\end{equation}
This mode has a positive KG self-product (\ref{eq:KG_product}).\footnote{We refer to $\langle f_{\omega\ell m},f_{\omega'\ell' m'}\rangle_{\text{KG}}$ as ``self-product" rather than a norm, since it can be negative and is thus not a proper norm.} To show this explicitly, we evaluate the Klein--Gordon product on the null hypersurface $\Sigma_{\text{int}}$, defined by $v=v_{\rm int}=\mathrm{const.}$ in the near-horizon region. Using $(u,v,\theta,\phi)$ as coordinates, its future-directed null generator is $k^\mu=\left. \left(\frac{\partial}{\partial u}\right)^\mu\right|_{v=\text{const.}}$, which is also normal to $\Sigma_{\rm int}$. The oriented surface element can therefore be written as $\dd \Sigma^\mu=k^\mu r^2\,\dd u\,\dd\Omega$, where $\dd \Omega=\sin\theta\,\dd \theta\,\dd\phi$. The $r^2$ factor of the volume element cancels the $r^{-2}$ dependence of the mode functions, while the angular part of the integration produces  
\begin{equation}
\int \dd\Omega\,Y_{\ell m}(\theta,\phi)\,Y^*_{\ell' m'}(\theta,\phi)=\delta_{\ell'\ell}\delta_{m'm}.
\end{equation}
Hence, the KG self-product of $f^{\tup}_{\omega\ell m}$ reduces to a $u$ integral, i.e., 
\begin{equation}
\langle f^{\tup}_{\omega\ell m}, f^{\tup}_{\omega'\ell' m'}\rangle_{\text{KG}}=\frac{i}{4\pi\sqrt{\omega\omega'}}\delta_{\ell'\ell}\delta_{m'm}\int_{-\infty}^{+\infty}\dd u\,\left(e^{i\omega u}\partial_u e^{-i\omega' u}-e^{-i\omega' u}\partial_u e^{i\omega u}\right)=\delta(\omega'-\omega)\delta_{\ell'\ell}\delta_{m'm}. \label{eq:mode_up_self_product}
\end{equation}
The modes are delta-normalized, so their self-product formally contains $\delta(0)$. To build properly normalized modes, which are also (partially) localized, we construct wavepackets, following Hawking's recipe \cite{Hawking_1975}. For a mode $\text{X}$ with the plane-wave form $f^X_{\omega\ell m}=\frac{1}{r\sqrt{4\pi\omega}}e^{-i\omega u}\,Y_{\ell m}$ for outgoing waves (or the same form with $u$ replaced by $v$ for ingoing waves), we define the wavepacket mode by
\begin{equation}
W^X_{jn\ell m}=\frac{1}{\sqrt{\epsilon}}\int_{j\epsilon}^{(j+1)\epsilon}\dd\omega\,e^{2\pi i\omega n/\epsilon}f^X_{\omega\ell m}, \label{eq:wavepacket_construction}
\end{equation}
where $j\in\mathbb{N}_0$, $n\in \mathbb{Z}$, and $\epsilon$ is a positive real number with units of frequency. Wavepackets of the form \eqref{eq:wavepacket_construction} have frequency support in the range $[j\epsilon, (j+1)\epsilon]$, with a central frequency $\omega_j=\left(j+\frac{1}{2}\right)\epsilon$, and, in real space, they are peaked around $u_n=2\pi n/\epsilon$ if $f^X_{\omega\ell m}$ is an outgoing mode or $v_n=2\pi n/\epsilon$ if it is an ingoing mode. Using \cref{eq:wavepacket_construction,eq:mode_up_self_product}, we can compute the product of wavepacket modes
\begin{align}
\nonumber
\langle W^{X}_{jn\ell m}, W^{X}_{j'n'\ell' m'}\rangle_{\text{KG}}&=\delta_{\ell'\ell}\delta_{m'm}\,\frac{1}{\epsilon}\int_{j\epsilon}^{(j+1)\epsilon}\dd\omega\,\int_{j'\epsilon}^{(j'+1)\epsilon}\dd\omega'\, e^{2\pi i(n'\omega'-n\omega)/\epsilon}\,\delta(\omega'-\omega)\\ 
\nonumber
&=\delta_{j'j}\delta_{\ell'\ell}\delta_{m'm}\,\frac{1}{\epsilon}\int_{j\epsilon}^{(j+1)\epsilon}\dd\omega\,e^{2\pi i(n'-n)\omega/\epsilon}\\
&=\delta_{j'j}\delta_{n'n}\delta_{\ell'\ell}\delta_{m'm}.
\label{eq:wavepacket_KG_product}
\end{align}
In the following, we construct normalized wavepackets for the rest of the relevant modes following the prescription of \cref{eq:wavepacket_construction}. We retain the labels $(j,n,\ell,m)$ throughout, with $\omega_j=(j+1/2)\epsilon$ denoting the central frequency of the $j$-th frequency bin.

\subsubsection{Partner and progenitor modes of the Hawking mode}
To find the partner mode, i.e., the mode whose quantum state purifies the quantum state of the Hawking mode, as well as the progenitor modes of the Hawking radiation, we need to propagate the ``up" mode to $\mathcal{I}^-$ and decompose it into positive- and negative-frequency modes. Since a natural basis of solutions at $\mathcal{I}^-$ is given by the plane waves $e^{\pm i\omega v}$, we decompose the ``up" mode as
\begin{equation}
W^\tup_{jn\ell m}\big|_{\mathcal{I}^-}=W^{+}_{jn\ell m}+W^{-}_{jn\ell m}, \label{eq:up_mode_in_plus_and_minus}
\end{equation}
where
\begin{equation}
W^{+}_{jn\ell m}=\sum_{j',n'}\, A_{jn j'n'}\,W^{v+}_{j'n'\ell m}, \quad W^{-}_{jn\ell m}=\sum_{j',n'}\, B_{jnj'n'}\,W^{v-}_{j'n'\ell m}, \label{eq:modes_plus_and_minus}
\end{equation}
where $W^{v+}_{j'n'\ell m}$ and $W^{v-}_{j'n'\ell m}$ are positive- and negative-frequency wavepacket modes, respectively, made of the positive- and negative-frequency plane wave modes
\begin{equation}
f_{\omega\ell m}^{v+}=\frac{1}{r\sqrt{4\pi\omega}}e^{-i\omega v}\,Y_{\ell m}(\theta,\phi), \quad f_{\omega\ell m}^{v-}=\frac{1}{r\sqrt{4\pi\omega}}e^{+i\omega v}\,Y_{\ell m}(\theta,\phi), \label{eq: v_modes}
\end{equation}
and $A_{jnj'n'}, B_{jnj'n'}\in \mathbb{C}$ are the Bogoliubov coefficients. Since $\langle W^{v+}_{jn\ell m},W^{v+}_{j'n'\ell' m'} \rangle_{\text{KG}}=\delta_{j'j}\delta_{n'n}\delta_{\ell'\ell}\delta_{m'm}$ and $\langle W^{v-}_{jn\ell m},W^{v-}_{j'n'\ell' m'} \rangle_{\text{KG}}=-\delta_{j'j}\delta_{n'n}\delta_{\ell'\ell}\delta_{m'm}$, one finds
\begin{align}
\langle W^+_{jn\ell m},W^+_{jn\ell m} \rangle_{\text{KG}}=\sum_{j',n'}|A_{jnj'n'}|^2=:\alpha^2_{jn}, \label{eq:alpha_square}\\
\langle W^-_{jn\ell m},W^-_{jn\ell m} \rangle_{\text{KG}}=-\sum_{j',n'}|B_{jnj'n'}|^2=:-\beta^2_{jn}, \label{eq:beta_square}
\end{align}
where \cite{Hawking_1975}
\begin{align}
|\alpha_{jn}|^2&\approx \frac{e^{\hbar \omega_j/(\kB T_\tH)}}{e^{\hbar \omega_j/(\kB T_\tH)}-1}, \label{eq:alpha_jn}\\
|\beta_{jn}|^2&\approx \frac{1}{e^{\hbar \omega_j/(\kB T_\tH)}-1}. \label{eq:beta_jn}
\end{align}
The latter corresponds to the mean number of Hawking particles. The coefficients $\alpha_{jn}$ and $\beta_{jn}$ defined in this way satisfy $|\alpha_{jn}|^2-|\beta_{jn}|^2=1$ and will constitute the Bogoliubov coefficients of the diagonal two-mode transformation below. Note also that the magnitudes of $\alpha_{jn}$ and $\beta_{jn}$ do not depend on $n$ in the late-time stationary regime after the formation of the BH, as reflected in \cref{eq:alpha_jn,eq:beta_jn}.

Without any loss of generality\footnote{For the two-mode transformations considered here, the phases of the coefficients can be absorbed into phase redefinitions of the corresponding modes. We therefore take the coefficients to be real without loss of generality.\label{ftn:phase_shifter}}, we now take $\alpha_{jn},\beta_{jn}\in\mathbb{R}$ and define the normalized modes
\begin{equation}
W^{\tp}_{jn\ell m}:=\frac{W^{+}_{jn\ell m}}{\alpha_{jn}}, \quad W^{\td}_{jn\ell m}:=\frac{W^{-*}_{jn\ell m}}{\beta_{jn}}, \label{p_and_d_modes}
\end{equation} 
with self-products $\langle W^{\tp}_{jn\ell m},W^{\tp}_{jn\ell m} \rangle_{\text{KG}}=1$ and $\langle W^{\td*}_{jn\ell m},W^{\td*}_{jn\ell m} \rangle_{\text{KG}}=-1$. In terms of these modes, the Hawking (``up") mode decomposition~\eqref{eq:up_mode_in_plus_and_minus} can be written as
\begin{equation}
W^\tup_{jn\ell m}\big|_{\mathcal{I}^-}=\alpha_{jn}W^\tp_{jn\ell m}+\beta_{jn}W^{\td*}_{jn\ell m}. \label{eq:up_mode_in_p_and_d}
\end{equation}
The last expression identifies $W^{\mathrm p}_{jn\ell m}$ and $W^{\mathrm d *}_{jn\ell m}$ as the two normalized progenitor modes of the Hawking mode. In the asymptotic null past, each Hawking mode labeled by $(j,n,\ell,m)$ is a linear combination of these two wavepackets, the former having a positive KG self-product and the latter a negative KG self-product. \Cref{eq:up_mode_in_p_and_d} is the corresponding two-mode squeezing relation. 

This can be directly expressed in the more standard language of creation and annihilation operators. Following the standard canonical quantization scheme, after promoting the field $\Phi$ to an operator-valued distribution, one can define the relevant ladder operators as $\hat{a}^\tup_{jn\ell m}=\langle W^\tup_{jn\ell m},\hat{\Phi} \rangle_{\text{KG}}$, $\hat{a}^\tp_{jn\ell m}=\langle W^\tp_{jn\ell m},\hat{\Phi} \rangle_{\text{KG}}$, $\hat{a}^{\td\dagger}_{jn\ell m}=-\langle W^{\td*}_{jn\ell m},\hat{\Phi} \rangle_{\text{KG}}$. The first two modes define annihilation operators because they are positive self-product modes, while the last one defines a creation operator due to its negative self-product. The complementary ladder operators are defined by complex conjugation of the previous expressions, or, equivalently, by replacing the associated wavepacket mode with its complex conjugate and inserting an overall minus sign in the KG product. From these definitions, \cref{eq:up_mode_in_p_and_d} becomes
\begin{equation}
\hat{a}^\tup_{jn\ell m}\big|_{\mathcal{I}^-}=\alpha_{jn}\hat{a}^{\mathrm{p}}_{jn\ell m}-\beta_{jn}\hat{a}^{\mathrm{d}\dagger}_{jn\ell m}. \label{eq:a_up_in_a_p_ad_d}
\end{equation}
By construction, the partner mode, labeled ``dn" here, i.e., the mode whose quantum state purifies the mixed state of the ``up" mode and thus completes the two-mode squeezing transformation, is obtained from \cref{eq:up_mode_in_p_and_d} by exchanging ``p" and ``d", i.e., 
\begin{equation}
W^\tdn_{jn\ell m}\big|_{\mathcal{I}^-}=\alpha_{jn}W^\td_{jn\ell m}+\beta_{jn}W^{\tp*}_{jn\ell m}, \label{eq:dn_mode_in_p_and_d}
\end{equation}
or, in terms of ladder operators, 
\begin{equation}
\hat{a}^\tdn_{jn\ell m}\big|_{\mathcal{I}^-}=\alpha_{jn}\hat{a}^\td_{jn\ell m}-\beta_{jn}\hat{a}^{\tp\dagger}_{jn\ell m}, \label{eq:a_dn_in_a_p_ad_d}
\end{equation}
where $\hat{a}^\tdn_{jn\ell m}:=\langle W^\tdn_{jn\ell m}, \hat{\Phi} \rangle_{\text{KG}}$. Wald computed the partner mode ``dn" by reflecting the ``up" mode about $v=v_\tH$ at $\mathcal{I}^-$, followed by complex conjugation \cite{Wald_1975}. The important property to keep in mind is that the ``dn" mode crosses the horizon and falls inside the BH.

In summary, in this subsection, we have established that the pair of modes $(W^\tp_{jn\ell m},W^{\td*}_{jn\ell m})$, defined at $\mathcal{I}^-$, evolves to the pair $(W^{\tup}_{jn\ell m},W^{\tdn *}_{jn\ell m})$, the former of which has a positive self-product, giving rise, upon quantization, to an annihilation operator, while the latter has a negative self-product, giving rise, upon quantization, to a creation operator. This two-mode to two-mode scattering implements the diagonalization of the mode evolution of fixed $(j,n,\ell,m)$ sectors. 

\subsubsection{Late-time scattering}
As the Hawking quanta propagate away from the horizon in the BH exterior region, they experience the gravitational potential, which causes a fraction of them to be backscattered into the BH. Let $f^\tdown_{\omega\ell m}$ be the plane-wave mode associated with the backscattered Hawking quanta, and $f^\tout_{\omega\ell m}$ the outgoing mode transferring the Hawking quanta through the gravitational barrier to future null infinity $\mathcal{I}^+$. These modes have the form
\begin{align}
f^{\tdown}_{\omega \ell m}
&\approx\frac{1}{r\sqrt{4\pi\omega}}\,e^{-i\omega v}\,Y_{\ell m}(\theta,\phi),\, r\approx r_\tS \label{eq:down_mode}\\
f^{\tout}_{\omega \ell m}\big|_{\mathcal{I}^+}
&=\frac{1}{r\sqrt{4\pi\omega}}\,e^{-i\omega u}\,Y_{\ell m}(\theta,\phi). \label{eq:out_mode}
\end{align}
These are the output modes of the wave scattering taking place outside the BH. Their wavepackets are constructed in the same way as for the other modes, using \cref{eq:wavepacket_construction}. The input modes are $W^\tup_{jn\ell m}$ coming from near the horizon and a mode $W^\tin_{jn\ell m}$ coming from $\mathcal{I}^-$ supported at late times, i.e., large $v$-values, and constructed from the positive-frequency modes $f^{v+}_{\omega\ell m}$. All these modes are depicted in \cref{fig:Penrose_diagram}. 

These modes are related via a (classical) wave scattering process, described by
\begin{align}
W^{\tout}_{jn\ell m}&=T_{j\ell}W^\tup_{jn\ell m}+R_{j\ell}W^\tin_{jn\ell m},\\
W^{\tdown}_{jn\ell m}&=-R_{j\ell}W^\tup_{jn\ell m}+T_{j\ell}W^\tin_{jn\ell m},
\end{align}
where $T_{j\ell}$ and $R_{j\ell}$ are the transmission and reflection coefficients, which only depend on $\omega_j$ and $\ell$, and satisfy $|T_{j\ell}|^2+|R_{j\ell}|^2=1$. Without loss of generality, we take both $T_{j\ell}$ and $R_{j\ell}$ to be real (see footnote \ref{ftn:phase_shifter}). Then, since the greybody factors are defined as the transmission probability, we can identify $\Gamma_{j\ell}:=T^2_{j\ell}$, which also implies that $R_{j\ell}=\sqrt{1-\Gamma_{j\ell}}$. In terms of the ladder operators, 
\begin{align}
\hat{a}^{\tout}_{jn\ell m}&=\sqrt{\Gamma_{j\ell}}\,\hat{a}^\tup_{jn\ell m}+\sqrt{1-\Gamma_{j\ell}}\,\hat{a}^\tin_{jn\ell m}, \label{eq:a_out_in_a_up_and_a_in}\\
\hat{a}^{\tdown}_{jn\ell m}&=-\sqrt{1-\Gamma_{j\ell}}\,\hat{a}^\tup_{jn\ell m}+\sqrt{\Gamma_{j\ell}}\,\hat{a}^\tin_{jn\ell m}. \label{eq:a_down_in_a_up_and_a_in}
\end{align}
In the next subsection, we provide the details of how the greybody factors are computed. 

In summary, we have presented the mode decomposition in the collapsing geometry that characterizes both the Hawking effect and accretion. In particular, the full evolution can be decomposed into mode sectors of fixed values $(j,n,\ell,m)$. When propagated backward in time, the Hawking mode can be decomposed into the Hawking progenitor modes $W^\tp_{jn\ell m}$, $W^{\td\;*}_{jn\ell m}$---the former of which has a positive Klein--Gordon self-product while the latter has a negative one--- and a late-time mode $W^\tin_{jn\ell m}$ of positive self-product. The set of these modes defines an orthogonal basis $\bm{B}^\tin_{jn\ell m}=\{W^{\td\;*}_{jn\ell m}, W^\tp_{jn\ell m},W^\tin_{jn\ell m}\}$, with respect to the Klein--Gordon inner product, of the three-dimensional scattering subspace at $\mathcal I^-$, with self-products $(-1,+1,+1)$. The evolution of these basis elements results in a set of three modes defining an orthogonal basis $\bm{B}^\tout_{jn\ell m}=\{W^{\tdn\;*}_{jn\ell m},W^\tdown_{jn\ell m},W^\tout_{jn\ell m}\}$ at the Cauchy hypersurface $\mathcal{I}^+\cup H$, with self-products $(-1,+1,+1)$. 

\subsubsection{Initial state, particle 
emission, and accretion}
The spontaneous Hawking effect describes particle creation out of vacuum fluctuations propagating on the collapsing geometry. Assuming that the progenitor modes ``p" and ``d", as well as the late-time ingoing mode ``in", are all in the vacuum state $\ket{0}_\tp\otimes \ket{0}_\td\otimes \ket{0}_\tin$, defined by $\hat{a}^\tp_{jn\ell m}\ket{0}_\tp=0$, $\hat{a}^\td_{jn\ell m}\ket{0}_\td=0$, and $\hat{a}^\tin_{jn\ell m}\ket{0}_\tin=0$, respectively, it is straightforward to show, using \cref{eq:a_up_in_a_p_ad_d,eq:a_out_in_a_up_and_a_in}, that the mean number of particles detected by an observer at $\mathcal{I}^+$ is
\begin{equation}
\langle\hat{a}^{\tout\,\dagger}_{jn\ell m}\hat{a}^{\tout}_{jn\ell m} \rangle=\frac{\Gamma_{j\ell}}{e^{\hbar\omega_j/(\kB T_\tH)}-1}. \label{eq:particle_creation}
\end{equation}

In the case where the BH is placed in a thermal bath at temperature $T_\tE$, the incoming modes at $\mathcal I^-$ are no longer in their vacuum state, but in a thermal state of the form
\begin{align}
\hat{\rho}^\tE_{\omega}=\frac{1}{Z_\omega}\sum_{n=0}^{\infty}e^{-n \hbar \omega/(\kB T_{\tE})}\ket{n}\!\bra{n}_{\tE,\omega}, \label{eq:thermal_state}
\end{align}
where $Z_\omega:=\left[1-e^{-\hbar \omega/(\kB T_\tE)}\right]^{-1}$, $T_{\tE}$ is the temperature of the thermal bath and $\omega$ is the Killing frequency of inertial observers at $\mathcal{I}^-$. The mean particle number of that state is given by the Bose-Einstein distribution
\begin{equation}
n_\tE(\omega)=\frac{1}{e^{\hbar\omega/(\kB T_\tE)}-1}. \label{eq:nE}
\end{equation}

In the mode evolution, each sector is characterized by an index $j$ associated with Killing frequencies at $\mathcal{I}^+$. When the mode $W^{\tout}_{jn\ell m}$, with central frequency $\omega_j$, is propagated back to $\mathcal{I}^-$, it is decomposed into $W^\tp_{jn\ell m}$, $W^{\td*}_{jn\ell m}$, $W^\tin_{jn\ell m}$. Of these modes, only the last one propagates on the (effectively) static Schwarzschild geometry, so that its frequency $\omega_j$ is conserved all the way to past null infinity. The quantum state of this mode at $\mathcal{I}^-$ is given by \cref{eq:thermal_state} with $\omega\rightarrow \omega_j$, assuming the mode is sharply peaked around its central frequency. We denote this thermal state by $\hat{\rho}_\tin:=\hat{\rho}^{\tE}_{\omega_j}$. In contrast, the null rays connecting the late-time mode $W^{\tout}_{jn\ell m}$ with its progenitor modes $W^\tp_{jn\ell m}$ and $W^{\td *}_{jn\ell m}$ pass arbitrarily close to the horizon and through the collapsing geometry. When propagated backwards to $\mathcal{I}^-$, these modes therefore undergo the exponential blueshift characteristic of the Hawking effect \cite{Hawking_1975}. As a result, the frequencies associated with the progenitor modes are much larger than the thermal scale $k_{\mathrm{B}} T_\tE/\hbar$ for the environments considered here, so that their thermal occupation numbers are exponentially suppressed. We can therefore take the $\mathrm{p}$ and $\mathrm{d}$ sectors to be in their vacuum states to an excellent approximation. Hence, the total initial quantum state is $\ket{0}\!\bra{0}_\tp\otimes\ket{0}\!\bra{0}_\td\otimes\hat{\rho}_\tin$. Starting from this quantum state, the mean number of quanta observed at $\mathcal{I}^+$ is given by
\begin{equation}
\langle \hat{a}^{\tout\dagger}_{jn\ell m}\hat{a}^{\tout}_{jn\ell m} \rangle= \frac{\Gamma_{j\ell}}{e^{\hbar\omega_j/(\kB T_\tH)}-1}+\frac{1-\Gamma_{j\ell}}{e^{\hbar\omega_j/(\kB T_\tE)}-1}. \label{nout_thermal_input}
\end{equation}
The first term describes spontaneous Hawking particle creation, transmitted to infinity through the gravitational barrier with probability $\Gamma_{j\ell}$, while the second term describes the fraction of the ingoing thermal flux that is reflected by the gravitational potential, with probability $1-\Gamma_{j\ell}$, and redirected to $\mathcal{I}^+$. 

A fraction of the thermal bath goes through the barrier, with a transmission coefficient $\Gamma_{j\ell}$, via the ``down" mode, thereby depositing positive-energy particles from the bath into the BH. The mean number of accreted particles can be readily computed using \cref{eq:a_down_in_a_up_and_a_in} and the thermal initial state $\ket{0}\!\bra{0}_\tp\otimes\ket{0}\!\bra{0}_\td\otimes\hat{\rho}_\tin$, and reads
\begin{equation}
\langle \hat{a}^{\tdown\dagger}_{jn\ell m}\hat{a}^{\tdown}_{jn\ell m} \rangle=\frac{1-\Gamma_{j\ell}}{e^{\hbar\omega_j/(\kB T_\tH)}-1}+\frac{\Gamma_{j\ell}}{e^{\hbar\omega_j/(\kB T_\tE)}-1}. \label{eq:ndown_thermal_input}
\end{equation}
The first term corresponds to the backscattered Hawking particles, while the second describes the particles accreted from the thermal bath. In the main text, we sum over all modes to evaluate the net contribution of the bath's ingoing thermal flux to the accretion rate, and subsequently, to study how it influences the evolution of the BH mass. 

\subsection{Computation of greybody factors and of \texorpdfstring{$I_{\tph}(y)$}{Iph(y)}}
\label{apdx:greybody}

Here, we present the framework used to compute the greybody factors and the function $I_{\tph}(y)$ introduced in \cref{eq:Iy}. For a massless bosonic field of integer spin $s$ on Schwarzschild spacetime, the evolution of the reduced radial function can be written as \cite{Price_1972_II,Bardeen_1973,Arbey_2021}
\begin{equation}
\frac{\td^2\psi_{s\omega\ell}}{\td r_*^{\,2}}
+\frac{1}{c^2}\left[\omega^2-V_{s\ell}(r)\right]
\psi_{s\omega\ell}=0,
\label{eq:radial_mode_ODE_supp}
\end{equation}
where
\begin{equation}
r_*(r)=r+r_\tS\ln\left|\frac{r}{r_\tS}-1\right|,
\qquad
r_\tS=\frac{2GM}{c^2},
\end{equation}
and
\begin{equation}
V_{s\ell}(r)
=
c^2\left(1-\frac{r_\tS}{r}\right)
\left[
\frac{\ell(\ell+1)}{r^2}
+
(1-s^2)\frac{r_\tS}{r^3}
\right].
\end{equation}
The space of solutions admits the conserved product
\begin{equation}
\langle\psi_1,\psi_2\rangle
=
ic\left(
\psi_1^*\frac{\td\psi_2}{\td r_*}
-
\psi_2\frac{\td\psi_1^*}{\td r_*}
\right).
\label{eq:Wronskian_product}
\end{equation}
In either asymptotic region, where $V_{s\ell}\rightarrow0$, the normalized ingoing and outgoing solutions are
\begin{equation}
f^{\tin}_{\omega}(r)
=
\frac{1}{\sqrt{2\omega}}
e^{-i\omega r_*/c},
\qquad
f^{\tout}_{\omega}(r)
=
f^{\tin *}_{\omega}(r).
\end{equation}

To obtain the greybody factors, we solve \cref{eq:radial_mode_ODE_supp} imposing a purely ingoing solution close to the horizon. In the numerical calculation, the integration starts at
\begin{equation}
r_{\min}
=
r_\tS+10^{-6}\frac{GM}{c^2},
\end{equation}
where $\psi_{s\omega\ell}=f^\tin_\omega$ and its radial derivative are imposed as initial conditions. The solution is then propagated to a radius $r_{\max}$ for which
\begin{equation}
\frac{V_{s\ell}(r_{\max})}{\omega^2}\leq10^{-4},
\end{equation}
so that it can be accurately decomposed into freely propagating ingoing and outgoing waves,
\begin{equation}
\psi_{s\omega\ell}
=
A_{s\omega\ell}f^\tin_\omega
+
B_{s\omega\ell}f^\tout_\omega.
\end{equation}
The corresponding reflection probability is
\begin{equation}
\mathcal R_{s\omega\ell}
=
\frac{|B_{s\omega\ell}|^2}{|A_{s\omega\ell}|^2},
\end{equation}
and hence the greybody factor, i.e., the transmission probability, is
\begin{equation}
\Gamma_{s\omega\ell}
=
1-
\frac{
\left|\langle\psi_{s\omega\ell},f^\tout_\omega\rangle\right|^2
}{
\left|\langle\psi_{s\omega\ell},f^\tin_\omega\rangle\right|^2
}.
\label{eq:greybody_supp}
\end{equation}
As a numerical consistency check, we ensure that the following expression holds 
\begin{equation}
|A_{s\omega\ell}|^2-|B_{s\omega\ell}|^2=1.
\end{equation}

For the photon bath considered in the main text, we set $s=1$. We computed the greybody factors directly for $1\leq\ell\leq100$, sampling the rescaled frequency $x=GM\omega/c^3$ in steps of $\Delta x=0.01$. For each multipole, the numerical calculation covers the transition between the low-frequency regime, where $\Gamma_{x\ell}\simeq0$, and the high-frequency regime, where $\Gamma_{x\ell}\simeq1$. The frequency range was extended until these limits were reached with a tolerance of $10^{-6}$, after which we set the greybody factor to $0$ or $1$, respectively. 

At larger multipoles, the transition region is approximately translated towards higher frequencies according to the eikonal relation $\ell\simeq3\sqrt{3}\,x$. We therefore use
\begin{equation}
\Gamma^{\tph}_{x\ell}
\simeq
\Gamma^{\tph}_{x-(\ell-100)/(3\sqrt{3}),\,100},
\qquad
\ell>100.
\label{eq:greybody_shift}
\end{equation}
We explicitly checked this approximation against direct numerical calculations of the greybody factors for $112\leq\ell\leq151$, finding excellent agreement.

We then evaluated
\begin{equation}
I_{\tph}(y)
=
\int_0^{+\infty}\td x
\sum_{\ell=1}^{+\infty}
(2\ell+1)
\frac{x\Gamma^\tph_{x\ell}}
{e^{8\pi x/y}-1}
\end{equation}
numerically for $0.1\leq y\leq100$. We used $100$ logarithmically spaced values of $y$ and performed the frequency integral over
\begin{equation}
0.01\leq x\leq1000,
\end{equation}
including multipoles up to
\begin{equation}
\ell_{\max}
=
\left\lceil3\sqrt{3}\,x_{\max}\right\rceil
=
5197.
\end{equation}

The frequency scale selected by the thermal factor depends on $y$. Indeed, $99.04\%$ of the energy density of a blackbody at temperature $T_\tE$ lies within
\begin{equation}
\omega\in[0.1,10]\frac{k_\tB T_\tE}{\hbar},
\end{equation}
which corresponds to
\begin{equation}
x\in\frac{y}{8\pi}[0.1,10].
\end{equation}
For the range $0.1\leq y\leq100$, our upper integration bound therefore lies far beyond the relevant thermal frequencies. At very small $x$, the contribution is further suppressed by the greybody factors. For instance, already at $x=0.01$ the lowest photon multipole satisfies
\begin{equation}
\Gamma^{\tph}_{x=0.01,\ell=1}
\simeq7.6\times10^{-8},
\end{equation}
while higher multipoles are even more strongly suppressed.

\begin{figure}[t]
{\centering     
\includegraphics[width = 0.45\textwidth]{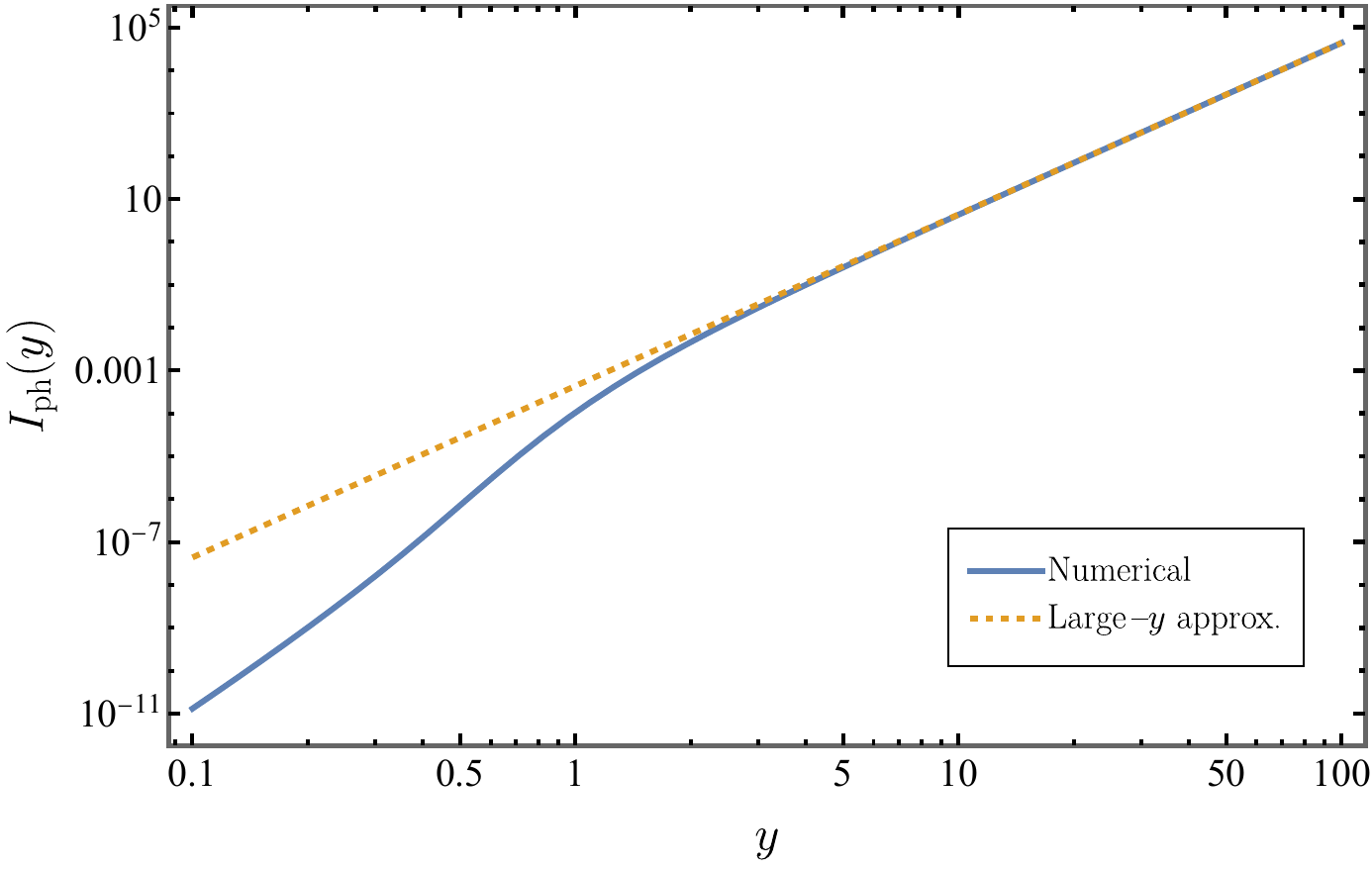}
}
\caption{Accretion rate $I_{\tph}(y)$ computed numerically from \cref{eq:Iy}, compared with the large-$y$ approximation~\eqref{eq:Iy_analytical}.} 
\label{fig:Iy}
\end{figure}

The resulting values of $I_\tph(y)$ were interpolated over $0.1\leq y\leq100$. In particular, we obtain
\begin{equation}
I_{\tph}(1)=1.05676\times10^{-4}.
\end{equation}
For $y>100$, the subsequent numerical evolution uses the large-$y$ asymptotic expression derived in the main text,
\begin{equation}
I_{\tph}(y)\simeq\frac{9}{20480}y^4,
\end{equation}
while for $y<0.1$ the accretion contribution is negligible compared with $I(1)$ and is set to zero in the numerical evolution. As shown in \cref{fig:Iy}, the analytical approximation 
agrees remarkably well with the numerical results at large $y$ values.

\end{document}